\documentclass[lettersize,journal]{IEEEtran}
\usepackage{amsmath,amsfonts}
\usepackage{algorithmic}
\usepackage{algorithm}
\usepackage{array}
\usepackage[caption=false,font=normalsize,labelfont=sf,textfont=sf]{subfig}
\usepackage{textcomp}
\usepackage{stfloats}
\usepackage{url}
\usepackage{verbatim}
\usepackage{graphicx}
\usepackage{xcolor}
\usepackage{newunicodechar}
\usepackage{amssymb}

\begin{document}

\title{Experimental Validation of Detecting a $1\%$ Change in Permittivity Enabled by Effective-Permittivity Model and Volumetric Slotted 1-D Photonic Crystal Resonator}

\author{
Ali Alhaj Abbas and
Ibraheem Al-Naib,~\IEEEmembership{Senior Member,~IEEE}
\thanks{\it{Corresponding author: Ali Alhaj Abbas}}
\thanks{Ali Alhaj Abbas is with the Interdisciplinary Research Center for Communication Systems and Sensing, King Fahd University of Petroleum \& Minerals, Dhahran 31261, Saudi Arabia.}
\thanks{Ibraheem Al-Naib is with the Interdisciplinary Research Center for Biosystems and Machines, King Fahd University of Petroleum \& Minerals, Dhahran 31261, Saudi Arabia, and the Bioengineering Department, King Fahd University of Petroleum \& Minerals, Dhahran 31261, Saudi Arabia}
}

\maketitle
\begin{abstract}
Experimental validation of small permittivity changes
using microwave resonant sensors remains challenging.
Controlled, repeatable, and well-characterized dielectric
perturbations are difficult to achieve with naturally
available reference materials. In addition, the resulting
microwave signatures are often weak and sensitive to
measurement conditions. This paper presents an
effective-permittivity-model-assisted experimental
approach for validating the detection of controlled
low-contrast effective-permittivity perturbations using
a volumetric slotted one-dimensional (1-D) photonic
crystal (PhC) resonator. The proposed  approach exploits the geometrically bounded sensing volume of the defect slot and the approximately uniform electric-field distribution along the perturbation direction. Controlled variations in the volume of a dielectric inclusion inside the slot are mapped to effective permittivity perturbations using a linear volume-fraction model. For experimental validation, a slotted 1-D PhC resonator and dielectric inclusions are fabricated from cyclic olefin copolymer (COC) using 3-D printing and characterized in the X-band. Two inclusion sets are designed to synthesize
effective-permittivity perturbations of 0.04 and 0.01. The experimentally characterized dielectric properties of COC and the measured dimensions of the resonator and inclusions are incorporated into the model and full-wave simulations. Three microwave sensing signatures are investigated: the resonance-frequency shift, peak-to-peak magnitude variation, and peak-to-peak phase variation. All three signatures exhibit highly linear responses, with coefficients of determination exceeding 0.975. The magnitude and phase signatures exhibit higher measurement repeatability and lower estimated detection limits than the frequency signature. Both signatures experimentally distinguish two samples whose synthesized effective permittivities differ by only 0.822\% of the unperturbed effective permittivity. The proposed approach provides both a modeling framework
and an experimental validation route for evaluating the
sensing limits of application-specific perturbations, in which a host medium may contain small-volume inclusions such as solutes, particles, or cells.
\end{abstract}


\maketitle

\section{Introduction}
\label{sec:introduction}

Permittivity sensing is a central topic in microwave science and engineering since dielectric properties can encode composition \cite{963159,7116367}, concentration \cite{8462783}, and the presence of nanoscale particles \cite{10251153}. This makes microwave sensors useful for characterizing a wide range of materials under test (MUTs), including engineered multilayered dielectrics \cite{5483170,6636056}, biological liquids \cite{11052281,10684304}, chemical mixtures \cite{5575442,10319343}, oil--water mixtures \cite{CHEN2023113697, Dehkalani2026}, and particulate suspensions \cite{10496547}. The most challenging sensing scenario is often not the discrimination of materials with sufficiently separated permittivities, such as air and water, or the measurement of absolute dielectric properties. Instead, it is the detection of two nearby states whose permittivities differ only slightly, for instance, at the $1\%$ level or below. Such low-contrast changes can appear in concentration sensing \cite{CUI2025117334,Piekarz2024}, thin-layer inspection \cite{6062377,al2019evaluation,101063}, impurity sensing in liquids \cite{11303942}, and cell or microparticle detection \cite{10057102}. In these cases, the difference between the measured signatures of two low-contrast MUT cases is weak and can be obscured by slight variations in sample thickness or volume, sample positioning, and measurement conditions \cite{10388312}.

High-$Q$ resonant microwave sensors with different resonant implementations, such as split-ring resonators (SRRs), complementary SRRs (CSRRs), stepped-impedance resonators (SIRs), spoof surface plasmon polariton (SSPP) structures, and substrate-integrated waveguide (SIW) cavities \cite{s24237696,11124850}, are attractive in this context. This is because they can translate weak dielectric perturbations into measurable changes in resonance frequency \cite{9763085,9894288,10356091,10791410,11098501,9170624,11015342,11420869}, magnitude \cite{10411852,10558717,mop34237,6827981}, and transmission- or reflection-mode phase \cite{11052281, 10229241,11162569,11174092,10269542}.

In application-specific studies \cite{CUI2025117334,Piekarz2024,11303942,10057102}, as well as studies targeting small engineered changes in sample thickness or volume \cite{9979780,10032793}, the measured response demonstrates sensitivity to the considered physical or chemical perturbation. However, the detected cases are typically defined by concentration, composition, particle presence, thickness, or volume, rather than by a known, controlled, small change in relative permittivity. Furthermore, in many planar resonant microwave sensors \cite{s24237696,11124850}, the MUT is surface-loaded on a localized near-field region. In such configurations, the electric field is usually concentrated around resonator gaps or edges, varies along the sensing surface, and decays rapidly in the direction normal to the resonator. Therefore, although two low-contrast materials may be measured separately, it is difficult to impose a small and known perturbation in relative permittivity ($\Delta\varepsilon_r$) within a bounded sensing volume. A controlled change in MUT volume, area, or thickness produces a microwave response that depends on the non-uniform electric-field distribution. As a result, the relation between the imposed material perturbation, the equivalent permittivity contrast, and the measured microwave signature is not straightforward.

\begin{figure}[!t]
    \centering
    \includegraphics[width=0.9\columnwidth]{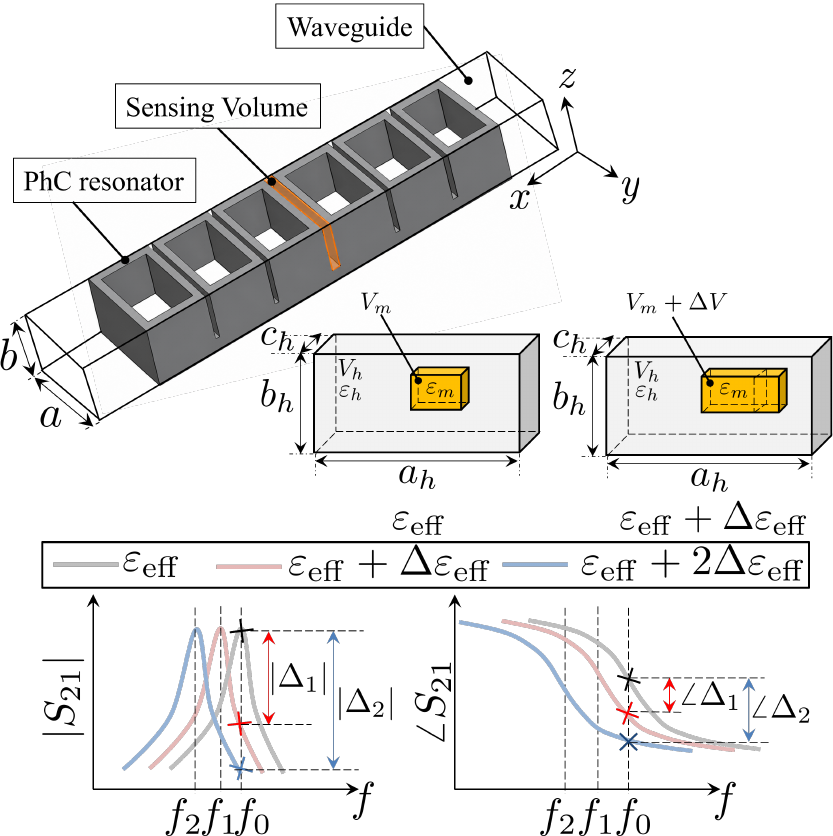}
    \caption{Schematic illustration of the proposed concept for experimentally validating low-percentage changes in permittivity. The approach combines: (1) a slotted 1-D photonic crystal (PhC) resonator, where the sensing volume is fully confined within the resonator defect region and represented by a cuboid host volume of dimensions ($a_h \times b_h \times c_h$); and (2) an effective-permittivity model, where a small inclusion-volume perturbation ($\Delta V$) inside the host produces a corresponding variation in the effective relative permittivity ($\Delta\varepsilon_{\mathrm{eff}}$). This effective perturbation leads to measurable changes in the resonance frequency ($\Delta f$), amplitude response ($\Delta |S_{21}|$), and phase response ($\Delta \angle S_{21}$).}
    \label{fig:Fig_1}
\end{figure}

A few studies have attempted to quantify small permittivity or thickness resolution more directly. For example, a resonant patch sensor for multilayer dielectric structures experimentally demonstrated sensitivity to a relative-permittivity difference of 0.046, corresponding to the contrast between air and Rohacell foam \cite{5483170}. However, this type of validation relies on the availability of physical materials with naturally close and accurately known permittivities. In practice, finding two low-loss reference materials with a prescribed relative permittivity difference of $1\%$ or less is not straightforward, especially when the target contrast is smaller than the available material tolerance or measurement uncertainty. Similarly, CSRR-based multilayer sensors have reported resolution analyses based on permittivity variations as small as ($\Delta\varepsilon=0.01$) \cite{6636056}. However, such values are mainly evaluated through simulated or analytical resonance shifts used for design optimization, while direct experimental validation of a controlled ($\Delta\varepsilon=0.01$) perturbation remains challenging.

To address these limitations, this work proposes an alternative validation approach for detecting low-contrast permittivity changes, enabled by effective-permittivity modeling within the bounded volumetric sensing region of a slotted 1-D photonic crystal resonator. The principle is illustrated in Fig.~\ref{fig:Fig_1}. Instead of relying on two reference materials with naturally close intrinsic permittivities, a prescribed effective-permittivity perturbation is synthesized by changing the volume fraction of a known inclusion material inside a bounded host volume. In this formulation, the host may represent a background medium, while the inclusion represents the perturbing material to be detected.

The proposed methodology exploits two intrinsic features of the slotted 1-D PhC resonator. (1) The defect slot inherently defines a bounded sensing volume and provides mechanical support for the dielectric inclusions. Conventional rectangular cavity perturbation techniques typically require careful sample positioning within the resonant field \cite{Shi2023} and may require dedicated sample holders and insertion mechanisms \cite{Orloff2014}. The proposed configuration simplifies sample positioning and allows the host volume to be determined directly from the slot geometry.
(2) The approximately uniform electric-field distribution along the perturbation direction enables controlled variations in the inclusion volume while maintaining approximately constant field weighting. Achieving this condition is challenging in surface-loaded planar resonators, where the electric field typically decays rapidly in the direction normal to the sensing surface and exhibits strong spatial variations along the surface.

Under these conditions, a controlled inclusion-volume perturbation ($\Delta V$) can be mapped to a corresponding effective permittivity perturbation ($\Delta\varepsilon_{\mathrm{eff}}$). The synthesized perturbation is detected through three microwave sensing signatures: the resonance frequency shift ($\Delta f$), the peak-to-peak magnitude variation ($\Delta|S_{21}|_{\mathrm{pp}}$), and the peak-to-peak phase variation ($\Delta\phi_{21,\mathrm{pp}}$). The proposed methodology thus establishes an experimental framework for evaluating low-contrast permittivity sensing limits by linking the inclusion volume, host-inclusion dielectric contrast, and measured microwave response. The detection capability of each signature is quantitatively evaluated through measurement repeatability, baseline variability, and limit-of-detection analyses.

The experimental results demonstrate the discrimination of two samples whose synthesized effective permittivities differ by only 0.822\% of the unperturbed effective permittivity. To the best of our knowledge, this is the first experimental demonstration of sub-1\% effective-permittivity discrimination through controlled inclusion-volume perturbations in a slotted 1-D PhC resonator.

The remainder of this paper is organized as follows.
Section~\ref{Sec: Resonator Geometry} presents the
resonator geometry, frequency response, and electric-field distribution. Section~\ref{Sec: Effective Permittivity Model} derives the effective permittivity model and maps a controlled volume perturbation to the corresponding effective-permittivity variation. Section~\ref{Sec: Experimental Validation} describes the experimental setup and validates the proposed methodology. {Section~\ref{Sec: Measurement Uncertainty and Detection Limit} evaluates measurement repeatability, positioning variability, and detection limits. Finally, Section~\ref{Sec: Conclusion} concludes the paper.

\section{Resonator Geometry}
\label{Sec: Resonator Geometry}

\begin{figure}[!t]
    \centering
    \includegraphics[width=0.9\columnwidth]{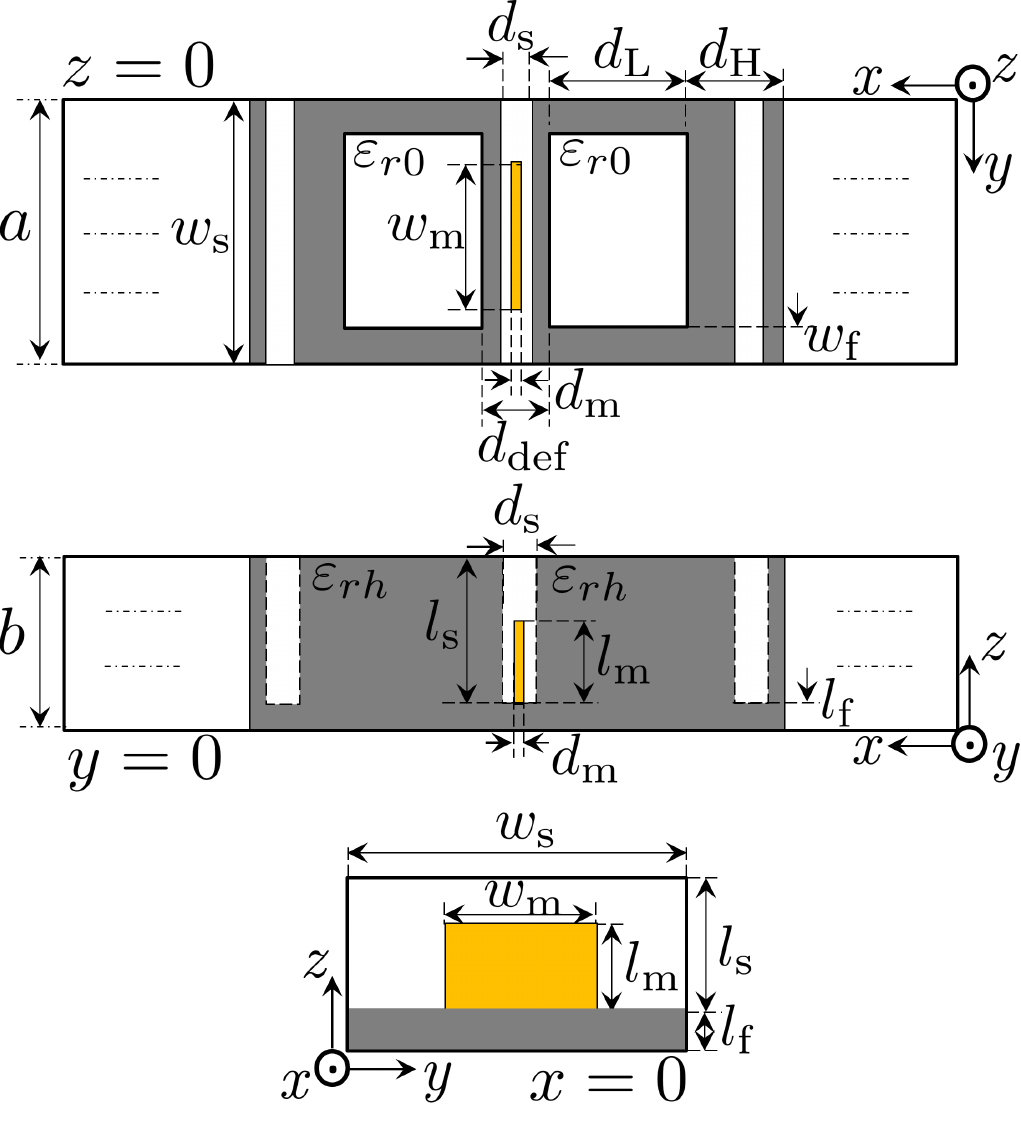}
    \caption{Geometry of the slotted 1-D PhC resonator integrated inside a rectangular waveguide with cross-sectional dimensions ($a \times b$). The resonator is shown using three orthogonal cross sections: the $xy$-plane at $z=0$, the $xz$-plane at $y=0$, and the $yz$-plane at $x=0$. The nominal geometrical dimensions are $a=w_\mathrm{s}=22.86$ mm, $b=10.16$ mm, $d_\mathrm{s}=0.8$ mm, $l_\mathrm{s}=9.3$ mm, $d_\mathrm{L}=8.61$ mm, $d_\mathrm{H}=5.68$ mm, and $d_{\mathrm{def}}=1.8$ mm, $w_\mathrm{f}=2$ mm, and $l_\mathrm{f}=0.86$ mm. The nominal relative permittivities of the low- and high-permittivity regions are ($\varepsilon_{r0}=1$) and ($\varepsilon_{rh}=2.35$), respectively.}
    \label{fig:Fig_2}
\end{figure}

\begin{figure}[!b]
    \centering
    \includegraphics[width=0.99\columnwidth]{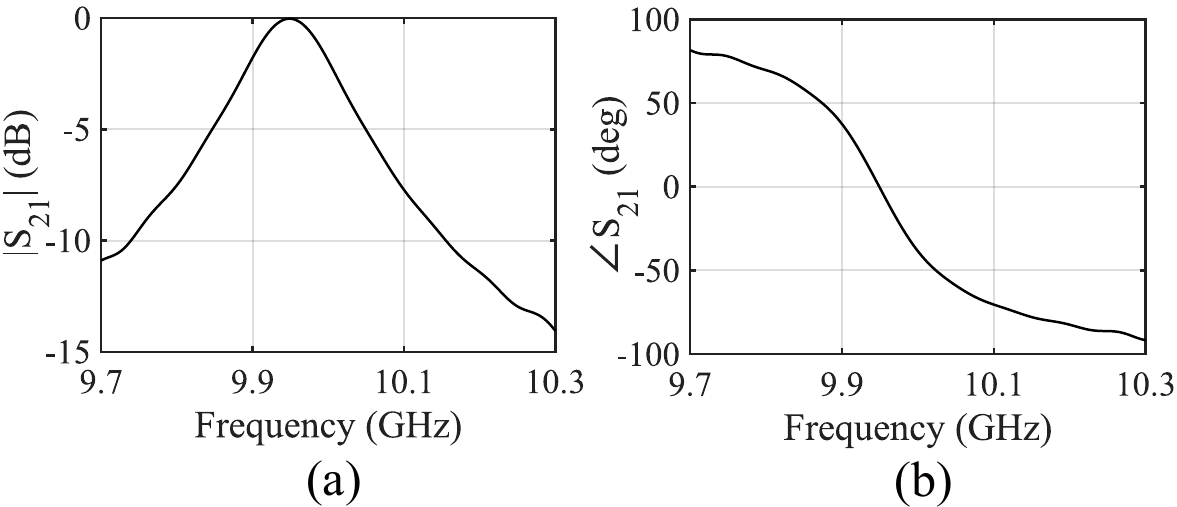}
    \caption{Transmission coefficient ($S_{21}$) response of the nominally designed slotted 1-D PhC resonator: (a) magnitude response in dB and (b) unwrapped phase response in degrees.}
    \label{fig:Fig_3}
\end{figure}

The resonator used in this work is based on the waveguide-integrated all-dielectric slotted 1-D PhC resonator reported in \cite{11420869}. The structure consists of a 1-D PhC cavity inserted inside a standard rectangular waveguide with cross-sectional dimensions ($a \times b$). The resonator is described using three orthogonal cross sections, as shown in Fig.~\ref{fig:Fig_2}. The PhC lattice is formed by alternating low- (L) and high- (H) permittivity layers, with nominal relative permittivities ($\varepsilon_{rl}=\varepsilon_{r0}$) and ($\varepsilon_{rh}=2.35$), respectively. The unit-cell period is ($d_\mathrm{H}+d_\mathrm{L}$), where $d_\mathrm{H}$ and $d_\mathrm{L}$ are the thicknesses of the high- and low-permittivity layers, respectively. A defect layer (D) with thickness ($d_{\mathrm{def}}$) is introduced at the center of the lattice to excite a localized defect mode inside the photonic bandgap. The lattice used in this study follows the sequence \((\mathrm{HL})^3\mathrm{D}(\mathrm{LH})^3\). In the present work, the previously reported slotted design is slightly modified by opening the sides of all slots. This modification provides direct lateral access to the sensing volume, allowing small solid inclusions to be inserted and removed reproducibly. The resonator remains mechanically supported by side supports of width ($w_\mathrm{f}$) and a base support of thickness ($l_\mathrm{f}$). The coordinate system is defined in Fig.~\ref{fig:Fig_2}, with the center of the defect slot taken as the coordinate origin. In this study, the volumetric sensing region is the central defect slot with dimensions ($d_\mathrm{s} \times w_\mathrm{s} \times l_\mathrm{s}$). This slot forms the bounded host volume into which inclusions of dimensions ($d_\mathrm{m} \times w_\mathrm{m} \times l_\mathrm{m}$) are inserted.

\begin{figure*}[!t]
    \centering
    \subfloat[]{
        \includegraphics[width=0.31\textwidth]{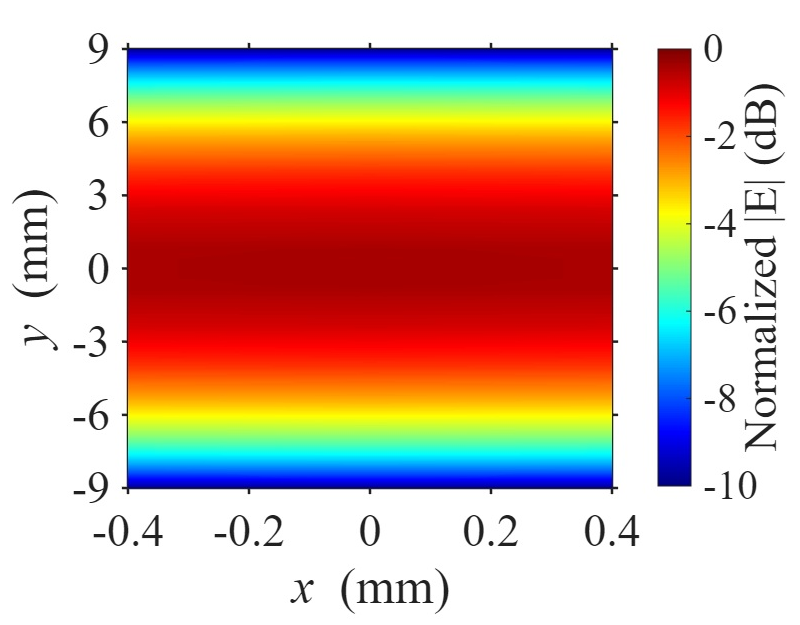}
        \label{fig:Fig_4a}
    }\hfill
    \subfloat[]{
        \includegraphics[width=0.31\textwidth]{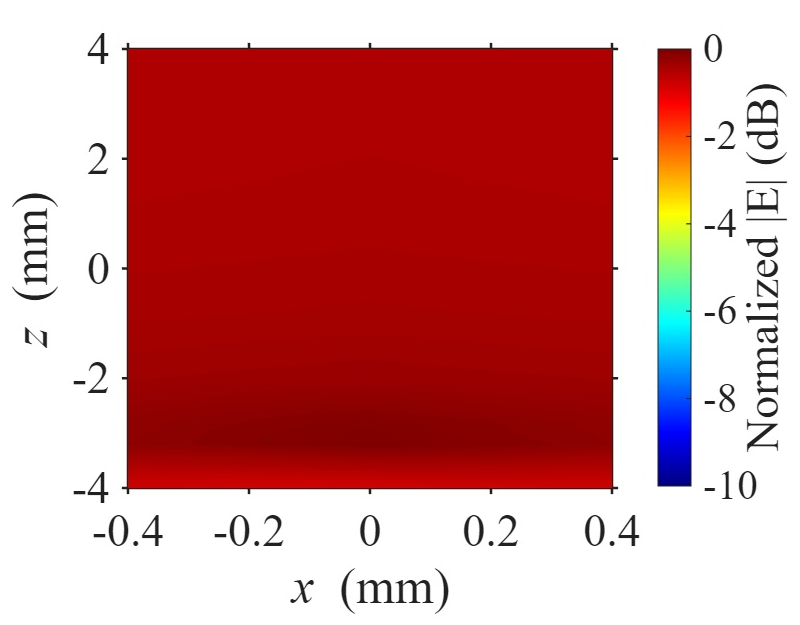}
        \label{fig:Fig_4b}
    }\hfill
    \subfloat[]{
        \includegraphics[width=0.31\textwidth]{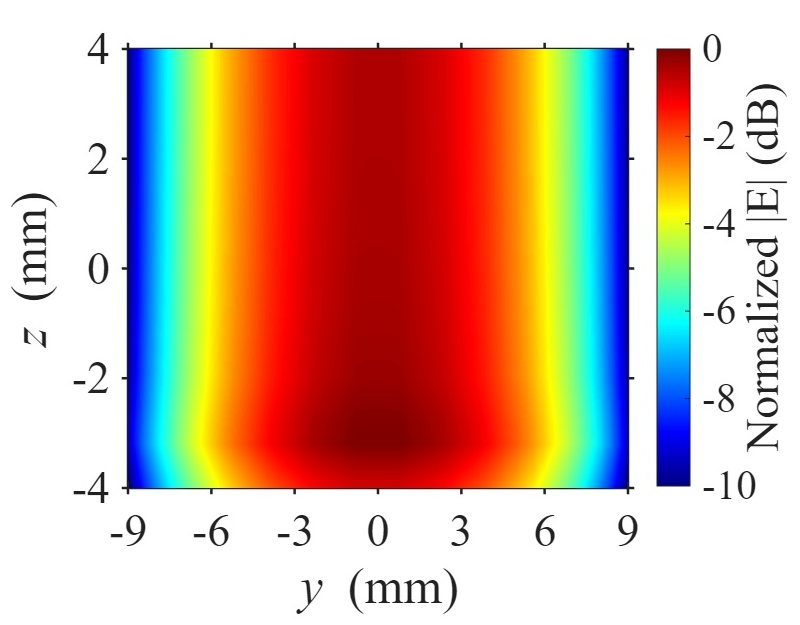}
        \label{fig:Fig_4c}
    }
    \caption{Electric-field distribution inside the defect slot of the nominally designed slotted 1-D PhC resonator, evaluated at the resonance frequency and normalized to the maximum electric-field magnitude in the full 3-D simulation domain. The field is shown on different cross-sectional planes: (a) the $xy$-plane at $z=0$ (b) the $xz$-plane at $y=0$, and (c) the $yz$-plane at $x=0$. The field maps show the electric-field spatial variation across the host region.}
    \label{fig:Fig_4}
\end{figure*}

Fig.~\ref{fig:Fig_3} shows the simulated transmission-coefficient response of the slotted resonator. The magnitude response in Fig.~\ref{fig:Fig_3}(a) exhibits a transmission peak at around $9.96$~GHz, corresponding to an even defect mode inside the photonic bandgap. The unwrapped phase response in Fig.~\ref{fig:Fig_3}(b) shows a transition around the same frequency and crosses $0^\circ$ at resonance. In this work, the analysis is based on $S_{21}$ because the defect mode appears as a clear transmission peak. Compared with a deep reflection notch, the transmission peak remains at a higher signal level and is therefore expected to be less affected by measurement noise. Perturbations introduced inside the defect slot are detected through changes in the transmission response $S_{21}$. Accordingly, the resonance-frequency shift $\Delta f$, the magnitude variation $\Delta|S_{21}|$, and the phase variation $\Delta\phi_{21}$ are defined as:

\begin{equation}
\Delta f = |f_{\mathrm{r},p}-f_{\mathrm{r},0}|,
\label{eq:1}
\end{equation}

\begin{equation}
\Delta |S_{21}|(f) = |S_{21,0}(f)|-|S_{21,p}(f)|,
\label{eq:2}
\end{equation}

and

\begin{equation}
\Delta \phi_{21}(f)=\phi_{21,0}(f)-\phi_{21,p}(f),
\label{eq:3}
\end{equation}

where the subscripts $0$ and $p$ denote the unperturbed and perturbed responses, respectively. Here, $f_{\mathrm{r},0}$ and $f_{\mathrm{r},p}$ are the corresponding resonance frequencies, and $\phi_{21}$ is the unwrapped phase of $S_{21}$. Based on \eqref{eq:1}--\eqref{eq:3}, three microwave sensing signatures are extracted: the resonance-frequency shift $\Delta f$, the peak-to-peak magnitude variation $\Delta|S_{21}|_{\mathrm{pp}}$, and the peak-to-peak phase variation $\Delta\phi_{21,\mathrm{pp}}$. The latter two are obtained by subtracting the minimum from the maximum value of the corresponding differential response over the investigated frequency range.

The electric-field distribution inside the defect slot is shown in Fig.~\ref{fig:Fig_4} at the resonance frequency, normalized to the maximum electric-field magnitude in the full 3-D simulation domain. The $xy$-plane at $z=0$, shown in Fig.~\ref{fig:Fig_4}(a), indicates that the field is nearly uniform across the slot thickness direction ($x$) within the range $|x|\leq 0.4 \mathrm{mm}$. Across this full slot thickness, the normalized field changes by less than $0.5$ dB. In contrast, the field varies more noticeably along the $y$-direction, following the transverse electric-field
profile of the dominant rectangular-waveguide mode. The field remains concentrated around the central region and gradually decreases toward the lateral sides of the slot; for example, it remains above $-5$ dB within ($|y|\leq 7 \mathrm{mm}$) and reaches around $-10.0$ dB near ($|y|\approx 9.0 \mathrm{mm}$). The $xz$-plane at $y=0$, shown in Fig.~\ref{fig:Fig_4}(b), confirms that the field is also nearly uniform along the slot depth direction ($z$) over the plotted range ($|z|\leq 4 \mathrm{mm}$), where the normalized field remains within $0.5$ dB. The $yz$-plane at $x=0$, shown in Fig.~\ref{fig:Fig_4}(c), further illustrates the combined variation along the width and depth of the sensing region: the field is strongest at the central region along $y$, while remaining nearly constant along $z$. 

These field characteristics guide the selection of
the inclusion geometry and perturbation direction.
The approximately uniform electric-field distribution
along the $z$-direction allows the inclusion volume to be varied while maintaining approximately constant
field weighting for a given inclusion cross section and position. The non-uniformity along the $y$-direction, however, can influence the sensing sensitivity for different inclusion widths, as discussed in Section~\ref{Sec: Experimental Validation}.

\section{Effective Permittivity Model}
\label{Sec: Effective Permittivity Model}

The objective of the proposed effective-permittivity model is to synthesize a prescribed low-contrast dielectric perturbation inside the bounded sensing volume of the slotted resonator. Rather than relying on two naturally available materials with low-contrast permittivities, the proposed approach generates a controlled effective-permittivity variation by changing the volume of an inclusion material inside a host medium. This establishes a controllable relation between the physical inclusion-volume perturbation ($\Delta V$) and the synthesized effective-permittivity perturbation ($\Delta\varepsilon_{\mathrm{eff}}$), which is subsequently observed through the perturbation of the resonator response and experimentally validated using cavity-perturbation measurements \cite{Klein1993,Donovan1993,Dressel1993}.

The effective permittivity of heterogeneous media has been extensively studied using dielectric-mixture theory. In general, the effective response depends not only on the constituent permittivities and their volume fractions, but also on the inclusion geometry, depolarization effects, and the electric-field distribution within each phase \cite{sihvola1999,1038664,deLoor1956}. Consequently, a linear volume-fraction model cannot be regarded as a universal description of arbitrary heterogeneous mixtures. In volume-averaged mixture formulations, the contribution of the inclusion phase depends on the electric field experienced by the inclusion, in addition to its volume fraction \cite[Ch.~I, p.~22]{deLoor1956}. Likewise, the same material volume fraction can lead to different effective permittivities depending on whether the constituent phases are arranged parallel or perpendicular to the electric flux \cite[Ch.~8, pp.~152--153]{sihvola1999}, \cite[Ch.~II, p.~29]{deLoor1956}. In the present work, the objective is to synthesize a controlled incremental effective-permittivity perturbation ($\Delta\varepsilon_{\mathrm{eff}}$) within a predefined sensing volume. As demonstrated in Section~\ref{Sec: Resonator Geometry}, the electric field is approximately uniform along the $z$-direction. The inclusion volume is therefore varied along this direction while maintaining the inclusion cross-sectional dimensions and position within each sample set. Under these conditions, the field weighting of the incremental inclusion volume is expected to remain approximately constant. A simplified linear volume-fraction model is adopted to describe the synthesized effective-permittivity perturbation \cite[Ch.~9, pp.~166--167]{sihvola1999}, \cite{1038664}.

\begin{figure}[!t]
    \centering
    \includegraphics[width=0.9\columnwidth]{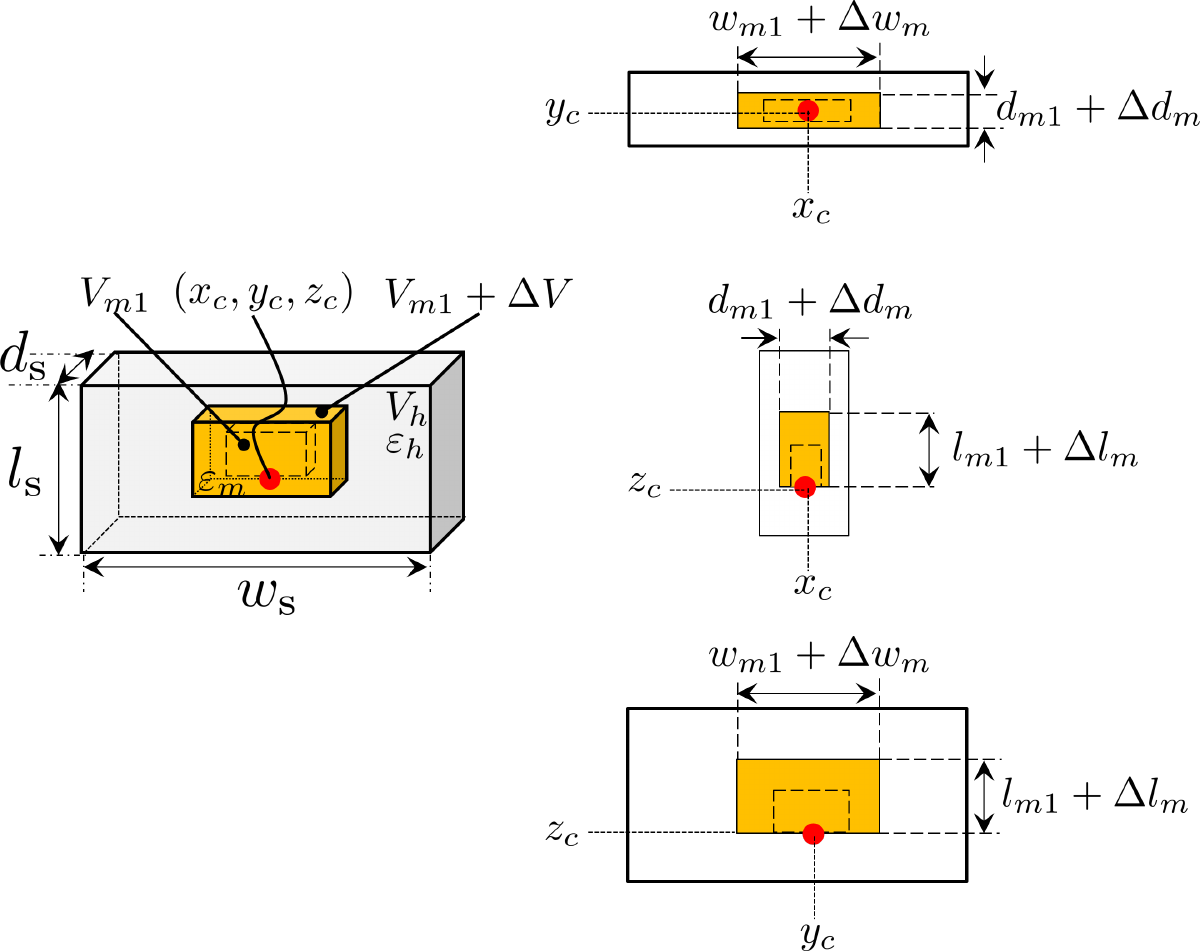}
    \caption{Schematic representation of the effective-permittivity perturbation model. The host sensing volume, with permittivity $\varepsilon_h$, is a cuboid of dimensions ($d_\mathrm{s} \times w_\mathrm{s} \times l_\mathrm{s}$) centered at the coordinate origin. A cuboid material inclusion, with permittivity $\varepsilon_m$ and initial volume $V_{m1}$, is placed inside the host and perturbed to $V_{m1}+\Delta V$. The inclusion location is defined by $(x_c,y_c,z_c)$, corresponding to the center of its base. The perturbation is described by the dimensional changes $d_{m1}+\Delta d_m$, $w_{m1}+\Delta w_m$, and $l_{m1}+\Delta l_m$, which are used to formulate the corresponding effective-permittivity variation.}
    \label{fig:Fig_5}
\end{figure}

As shown in Fig.~\ref{fig:Fig_5}, the bounded sensing volume inside the defect slot is defined as:

\begin{equation}
V_s=d_sw_sl_s
\label{eq:4}
\end{equation} where $d_s$, $w_s$, and $l_s$ denote the slot thickness, width, and depth, respectively. The host and inclusion materials have relative permittivities $\varepsilon_h$ and $\varepsilon_m$, respectively, and their dielectric contrast is defined as:

\begin{equation}
\Delta\varepsilon_e=\varepsilon_m-\varepsilon_h
\label{eq:5}
\end{equation}

For an inclusion volume $V_m$, the effective permittivity can be defined by a linear volume-fraction approximation as \cite{sihvola1999,deLoor1956}:

\begin{equation}
\varepsilon_{\mathrm{eff}}
=
\varepsilon_h
+
\frac{V_m}{V_s}\Delta\varepsilon_e
\label{eq:6}
\end{equation}

Consider two inclusion volumes $V_{m,1}$ and $V_{m,2}=V_{m,1}+\Delta V_m$. Their corresponding effective permittivities are
\begin{equation}
\varepsilon_{\mathrm{eff},1}
=
\varepsilon_h
+
\frac{V_{m,1}}{V_s}\Delta\varepsilon_e
\label{eq:7}
\end{equation}
and
\begin{equation}
\varepsilon_{\mathrm{eff},2}
=
\varepsilon_h
+
\frac{V_{m,2}}{V_s}\Delta\varepsilon_e
\label{eq:8}
\end{equation}

Subtracting \eqref{eq:7} from \eqref{eq:8} gives
\begin{equation}
\Delta\varepsilon_{\mathrm{eff}}
=
\frac{\Delta V_m}{V_s}\Delta\varepsilon_e
\label{eq:9}
\end{equation}

Defining the normalized volume perturbation as

\begin{equation}
\eta_V=\frac{\Delta V_m}{V_s}
\label{eq:10}
\end{equation}

The effective-permittivity perturbation becomes
\begin{equation}
\Delta\varepsilon_{\mathrm{eff}}
=
\Delta\varepsilon_e\eta_V
\label{eq:11}
\end{equation}

\begin{figure}[!t]
    \centering
    \includegraphics[width=1\columnwidth]{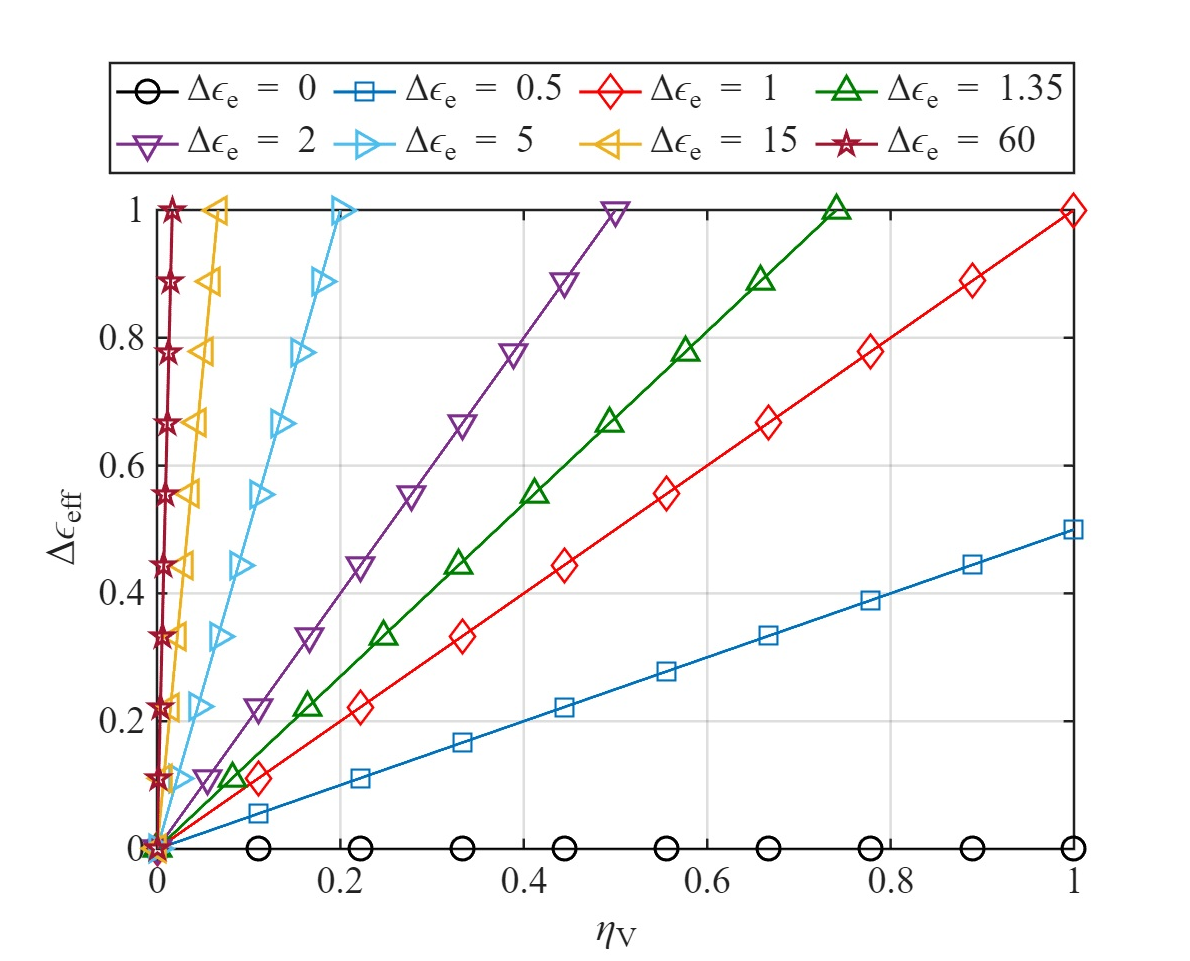}
    \caption{Calculated effective-permittivity variation
    $\Delta\varepsilon_{\mathrm{eff}}$ as a function of the normalized volume
    perturbation $\eta_V$ for different material
    contrasts $\Delta\varepsilon_e$.}
    \label{fig:Fig_6}
\end{figure}

Equation~\eqref{eq:11} is the fundamental relation used to synthesize controlled effective-permittivity perturbations. It shows that the generated $\Delta\varepsilon_{\mathrm{eff}}$ depends on two independent quantities: the dielectric contrast between the inclusion and the host material, $\Delta\varepsilon_e$, and the normalized inclusion-volume perturbation, $\eta_V$. The effective-permittivity perturbation may be either positive or negative depending on the sign of $\Delta\varepsilon_e$: An inclusion with a higher permittivity than the host medium ($\varepsilon_m>\varepsilon_h$) produces a positive effective-permittivity perturbation, whereas an inclusion with a lower permittivity ($\varepsilon_m<\varepsilon_h$) results in a negative perturbation.

It is important to note that the perturbation is governed by the normalized volume perturbation $\eta_V=\Delta V_m/V_s$, rather than by the absolute inclusion-volume change $\Delta V_m$. Consequently, the same physical volume increment can produce different effective-permittivity perturbations for different sensing volumes. In other words, the achievable effective-permittivity resolution depends on the relative inclusion-volume change within the bounded sensing region. Once the sensing volume and dielectric contrast is fixed, as in our proposed X-band resonator, the required physical inclusion-volume resolution is uniquely determined for a prescribed effective-permittivity perturbation.

Fig.~\ref{fig:Fig_6} illustrates the synthesized effective-permittivity perturbation as a function of the normalized inclusion-volume perturbation for several values of the material contrast $\Delta\varepsilon_e$. As expected from \eqref{eq:11}, the relation is perfectly linear, and the slope of each curve is equal to the material contrast. For example, to synthesize an effective-permittivity perturbation of $\Delta\varepsilon_{\mathrm{eff}}=0.01$, the required normalized inclusion-volume perturbation decreases from $2\%$ for $\Delta\varepsilon_e=0.5$, to $0.74\%$ for $\Delta\varepsilon_e=1.35$, $0.07\%$ for $\Delta\varepsilon_e=15$, and only $0.02\%$ for $\Delta\varepsilon_e=60$. These values demonstrate that increasing the dielectric contrast substantially reduces the required perturbation volume. This reduction comes at the expense of fabrication accuracy, since increasingly smaller volume increments must be precisely realized to experimentally synthesize low-contrast effective-permittivity perturbations. Conversely, lower dielectric contrasts require larger and therefore easier-to-control perturbation volumes, although identifying naturally available host--inclusion material pairs with such small dielectric contrasts is also challenging. This tradeoff should therefore be considered when selecting the host and inclusion materials for the experimental validation.

Among the material contrasts shown in Fig.~\ref{fig:Fig_6}, a representative value of $\Delta\varepsilon_e=1.35$ is adopted for the initial design of the dielectric inclusions. Such a contrast can be readily realized using commercially available dielectric materials while still providing sufficiently large perturbation volumes for accurate fabrication. 

The proposed model permits the perturbation volume to be varied through any combination of the inclusion dimensions shown in Fig.~\ref{fig:Fig_5}. However, the electric-field distributions presented in Fig.~\ref{fig:Fig_4} indicate that the field is approximately uniform along both the $x$- and $z$-directions. Since the slot thickness along the $x$-direction is limited to only $0.8$ mm, varying the inclusion thickness provides only a very small perturbation range. In contrast, the slot depth along the $z$-direction is larger, providing sufficient space for accurately controlling the perturbation while maintaining a near-constant electric-field distribution. Therefore, the perturbation is introduced exclusively by varying the inclusion length $l_m$, while keeping the remaining inclusion dimensions constant, i.e.,

\begin{equation}
\Delta d_m=\Delta w_m=0
\label{eq:12}
\end{equation}
Accordingly, the corresponding inclusion-volume perturbation is:

\begin{equation}
\Delta V_m=d_mw_m\Delta l_m
\label{eq:13}
\end{equation}

Substituting \eqref{eq:13} into \eqref{eq:10} gives:

\begin{equation}
\eta_V
=
\frac{d_mw_m}{d_sw_sl_s}\Delta l_m
\label{eq:14}
\end{equation}

Defining the normalized inclusion cross-sectional area as:

\begin{equation}
A_n=\frac{d_mw_m}{d_sw_s}
\label{eq:15}
\end{equation} the normalized volume perturbation can be expressed as the product of the area ratio and the length-perturbation ratio:

\begin{equation}
\eta_V
=
A_n\frac{\Delta l_m}{l_s}
\label{eq:16}
\end{equation}

This reduces the perturbation design to a single controlled geometrical degree of freedom, namely the inclusion length variation $\eta_l = \Delta l_m/l_s$, for a fixed $A_n$.

Finally, substituting \eqref{eq:16} into \eqref{eq:11} yields:

\begin{equation}
\Delta\varepsilon_{\mathrm{eff}}
=
\Delta\varepsilon_e A_n
\frac{\Delta l_m}{l_s}
\label{eq:17}
\end{equation}

\begin{figure}[!t]
    \centering
    \includegraphics[width=\columnwidth]{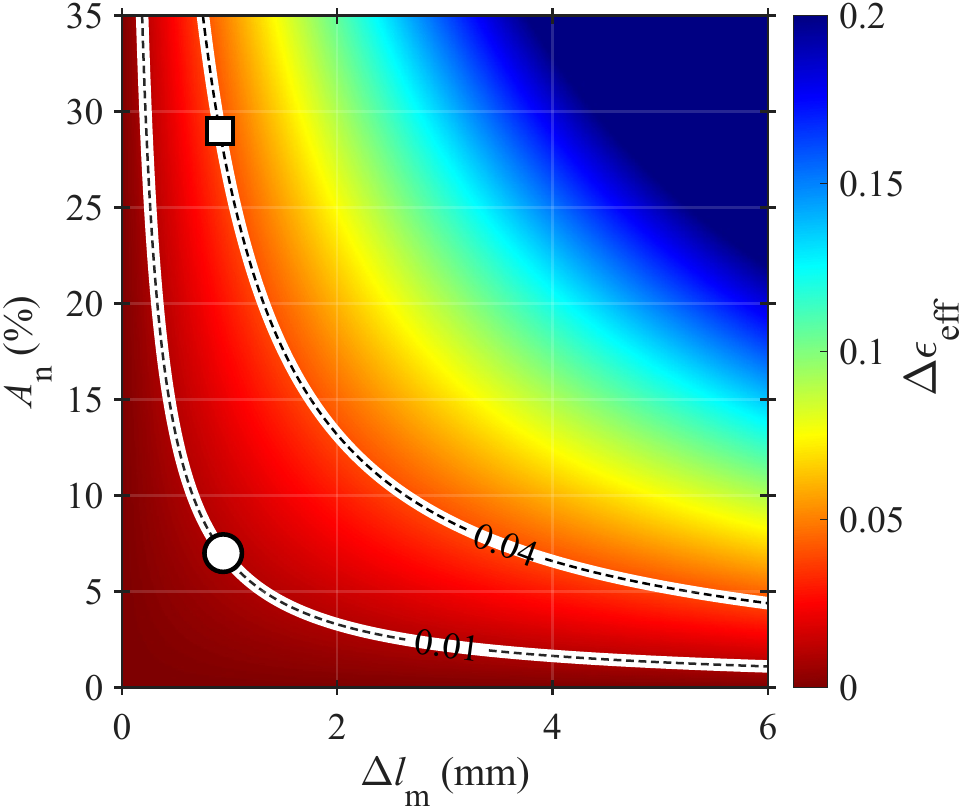}
    \caption{
    Design map of the effective-permittivity perturbation $\Delta\varepsilon_{\mathrm{eff}}$ as a function of the inclusion-length perturbation $\Delta l_m$ and the normalized inclusion cross-sectional area $A_n$, for a nominal dielectric contrast of $\Delta\varepsilon_e=1.35$ and a slot depth of $l_s=8.89$~mm. The highlighted contour lines and markers indicate the target effective-permittivity perturbations of 0.04 and 0.01 and their selected nominal design points.}
\label{fig:Fig_7}
\end{figure}

Fig.~\ref{fig:Fig_7} presents the corresponding design map for the representative material contrast $\Delta\varepsilon_e=1.35$. The horizontal axis represents the physical inclusion-length perturbation $\Delta l_m$, while the vertical axis represents the normalized inclusion cross-sectional area $A_n$. The color map gives the synthesized effective-permittivity perturbation $\Delta\varepsilon_{\mathrm{eff}}$ calculated using \eqref{eq:17}. Therefore, the figure directly translates the geometrical design parameters of the inclusion into the effective-permittivity perturbation for experimental validation. For a fixed material contrast, the same $\Delta\varepsilon_{\mathrm{eff}}$ can be obtained using different combinations of $A_n$ and $\Delta l_m$. A larger $A_n$ requires a smaller length perturbation, while a smaller $A_n$ requires a longer inclusion perturbation. This illustrates the main geometric trade-off of the proposed model: increasing the transverse inclusion area reduces the required length change, whereas reducing the transverse area provides finer control through larger, easier-to-fabricate length increments. For the present investigation, two practical design points are selected based on material availability and fabrication considerations. In particular, an inclusion-length perturbation of approximately $1$~mm is selected based on fabrication considerations. The corresponding normalized cross-sectional areas are approximately $A_n=28.9\%$ and $A_n=6.8\%$ for target effective permittivity perturbations of $\Delta\varepsilon_{\mathrm{eff}}=0.04$ and $\Delta\varepsilon_{\mathrm{eff}}=0.01$, respectively. These two design points guide the fabrication of the dielectric inclusions used for experimental validation.

The selection of the inclusion position within the sensing volume is also guided by the electric-field distribution presented in Fig.~\ref{fig:Fig_4}. Since the electric field reaches its maximum value at the center of the slot in both the $x$- and $y$-directions, the inclusion cross-sectional area is centered at $x_c=0$ and $y_c=0$ to maximize the interaction with the resonant field and, consequently, the sensitivity. Along the $z$-direction, the samples are positioned with their base resting on the slot support, corresponding to $z_c=-l_s/2$.

\section{Experimental Validation}
\label{Sec: Experimental Validation}

This section experimentally validates the proposed effective permittivity perturbation methodology using the slotted 1-D PhC resonator presented in Section~\ref{Sec: Resonator Geometry} and the design procedure developed in Section~\ref{Sec: Effective Permittivity Model}. Based on the proposed effective-permittivity model, two nominal perturbation levels of $\Delta\varepsilon_{\mathrm{eff}}=0.01$ and $\Delta\varepsilon_{\mathrm{eff}}=0.04$ are selected. Solid dielectric inclusions are fabricated according to these nominal design targets, and the resulting perturbations are evaluated through the resonance-frequency shift, transmission-magnitude variation, and phase variation. The measured responses are finally compared with full-wave simulations to validate the proposed methodology.

For the experimental implementation, the sensing volume dimensions are slightly modified to facilitate the insertion of the resonator into the standard X-band rectangular waveguide. Accordingly, the nominal sensing volume dimensions are selected as $d_s=0.8$ mm, $w_s=22$ mm, and $l_s=8.89$ mm. The inclusion dimensions are recalculated using the modified sensing volume while preserving the normalized inclusion cross-sectional area $A_n$ obtained from the design map in Fig.~\ref{fig:Fig_7}. The dimensional characterization of the fabricated resonator, detailed in Section~S2-A of the Supplementary Material, yields sensing-slot dimensions of $d_s=0.9951$ mm, $w_s=21.7530$ mm, and $l_s=8.8290$ mm, corresponding to a sensing volume of approximately $V_s=191.11$~mm$^3$. These dimensions are used to calculate the synthesized effective-permittivity perturbations and reconstruct the resonator geometry for the full-wave simulations.

\begin{figure}[!b]
    \centering
    \includegraphics[width=0.9\columnwidth]{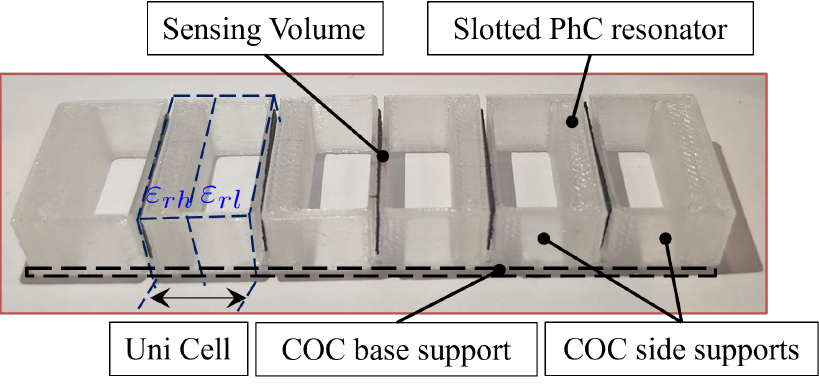}
    \caption{Fabricated slotted 1-D PhC resonator prototype used for experimental validation. The unit cells are formed by alternating layers of air and COC, while the central slot defines the sensing volume.}
    \label{fig:Fig_8}
\end{figure}

\begin{figure}[!t]
    \centering
    \includegraphics[width=0.9\columnwidth]{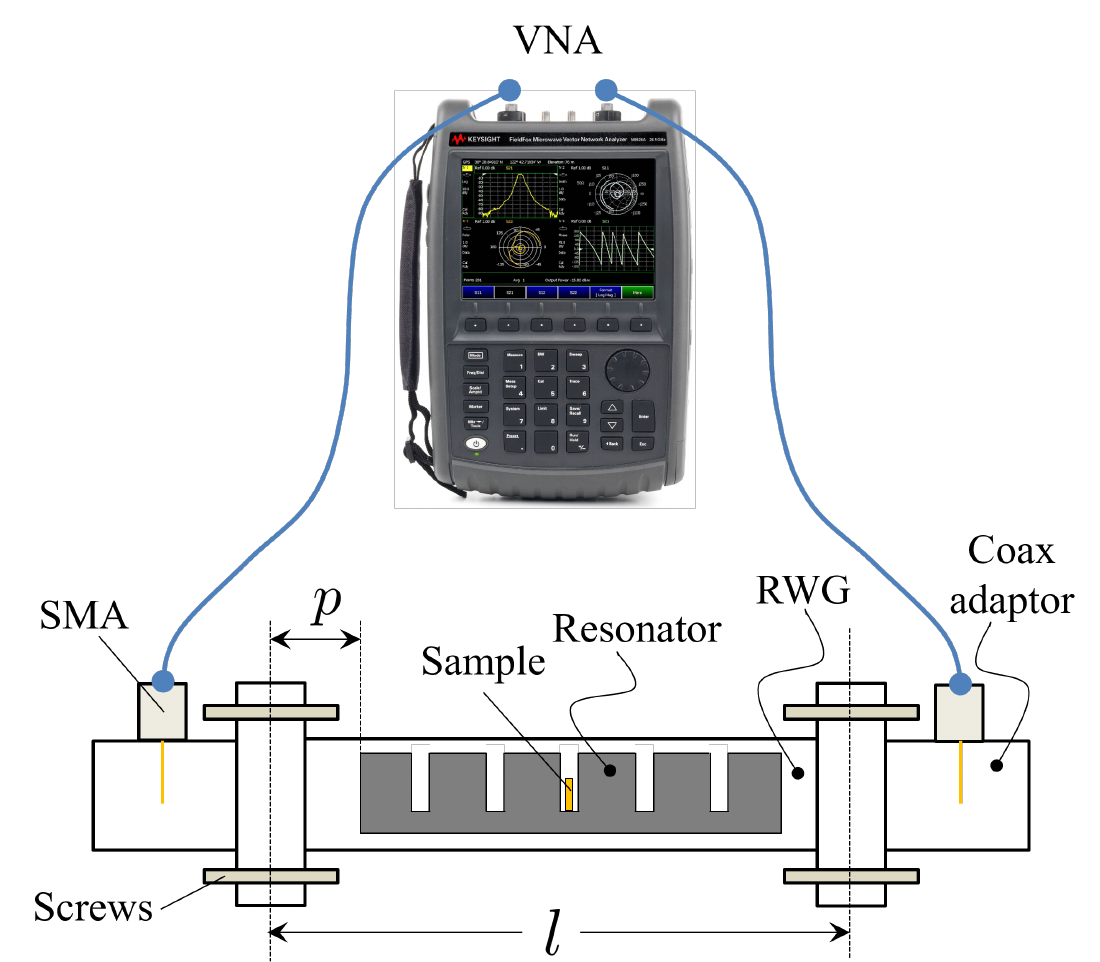}
    \caption{Experimental setup used for measuring the transmission coefficient of the 1-D PhC resonator under volume or permittivity perturbation. The resonator is inserted inside a rectangular waveguide of length $l=15$ cm and connected to the VNA through coaxial-to-waveguide adapters. The parameter $p$ denotes the longitudinal position of the resonator with respect to the adapter--waveguide interface.}
    \label{fig:Fig_9}
\end{figure}

Fig.~\ref{fig:Fig_8} shows the fabricated slotted 1-D PhC resonator used for the experimental validation. The resonator is manufactured using a Bambu Lab X1E 3-D printer from alternating cyclic olefin copolymer (COC) dielectric layers ($\varepsilon_{\mathrm{rh}}=2.35$, nominal value \cite{TOPAS2023}) and air gaps to realize the 1-D photonic-crystal structure. The defect slot forms the bounded sensing volume introduced in Section~\ref{Sec: Resonator Geometry}, while the side openings provide direct access for inserting and removing the fabricated inclusion samples. The experimentally characterized dielectric properties of COC, obtained from seven repeated measurements as
detailed in Section~S1 of the Supplementary Material, are $\varepsilon_r'=2.27384\pm0.00061$ and $\tan\delta=0.003013\pm0.000053$, reported as mean $\pm$ one standard deviation (SD). The mean value of $\varepsilon_r'$ is used to calculate the synthesized effective-permittivity perturbations, while both mean dielectric properties are used in the full-wave simulations.

The experimental setup used for the measurements is shown in Fig.~\ref{fig:Fig_9}. The fabricated resonator is inserted inside a standard X-band rectangular waveguide with a total length of 15~cm and connected to a vector network analyzer (VNA, Keysight N9952A, 50~GHz) through coaxial-to-waveguide adapters. The resonator position inside the waveguide is denoted by $p$, measured from the adapter--waveguide interface. During all measurements, the resonator is positioned such that $p=0$, corresponding to the resonator being placed directly at the adapter--waveguide interface. This position is maintained throughout the measurements to minimize the influence of resonator positioning on the measured microwave signatures. The repeatability associated with the resonator positioning is evaluated later in Section~\ref{Sec: Measurement Uncertainty and Detection Limit}.

Prior to the measurements, a full two-port calibration is performed at the coaxial ports of the VNA. The transmission coefficient $S_{21}$ is measured over the frequency range from 9.7 to 10.3~GHz using 4001 frequency points, corresponding to a frequency resolution of 0.15~MHz. The intermediate-frequency (IF) bandwidth is fixed at 10~kHz to maximize the signal-to-noise (SNR) ratio while maintaining a practical measurement time. Since the proposed methodology targets very small effective-permittivity perturbations, additional precautions are taken to minimize unwanted measurement variations. The RF cables remain fixed throughout the entire measurement campaign, and the resonator is always inserted into and removed from the waveguide through the same port to ensure consistent positioning. For each baseline configuration, ten reference responses are measured and averaged. Each inclusion sample is measured ten times. The sensing signatures are extracted from each measurement with respect to the corresponding averaged reference response. The mean and SD of each sensing signature are then calculated.

\begin{figure}[!b]
    \centering
    \includegraphics[width=0.85\columnwidth]{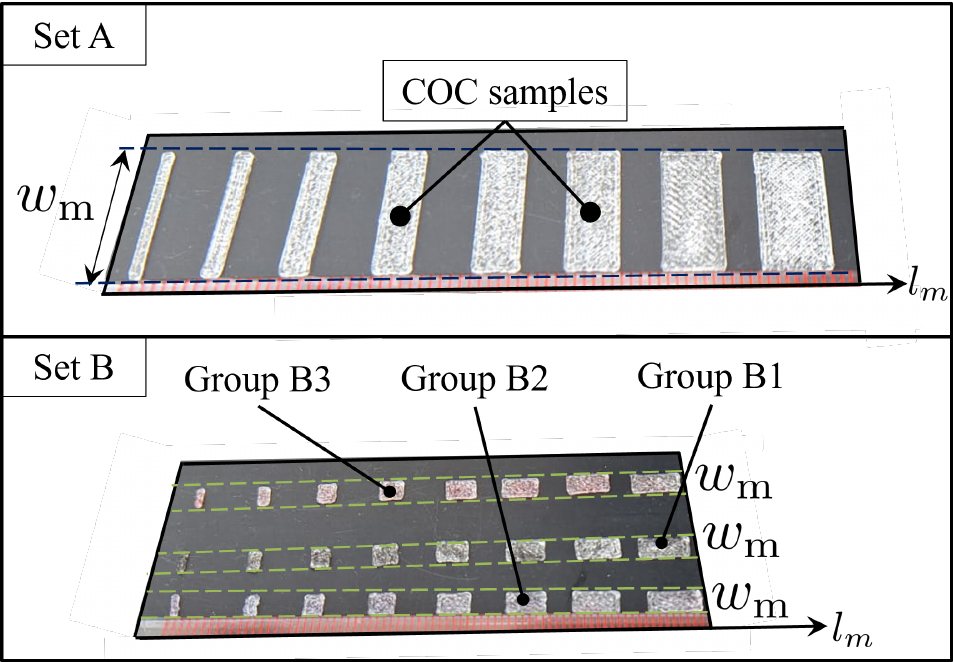}
    \caption{COC inclusion samples used for experimental validation. The nominal inclusion thickness is $d_m=0.3$~mm for all samples, while the nominal inclusion lengths are $l_m=1.03, 2.05, 3.08, 4.11, 5.13, 6.16, 7.19,$ and $8.21$~mm. Two sample sets are considered: Set A with a nominal width of $w_m=17$~mm and Set B with a nominal width of $w_m=4$~mm. For Set B, three independently fabricated sample groups (B1--B3) are used to evaluate repeatability.
}
    \label{fig:Fig_10}
\end{figure}

\begin{table}[!t]
\caption{
Actual inclusion lengths and corresponding synthesized
effective-permittivity perturbations for Sets A, B1,
and B2, obtained using the material and dimensional
characterization detailed in Sections~S1 and S2 of the Supplementary Material.
}
\label{tab:tab_1}
\centering
\setlength{\tabcolsep}{3.5pt}
\begin{tabular}{c cc cc cc}
\hline
& \multicolumn{2}{c}{Set A}
& \multicolumn{2}{c}{Set B1}
& \multicolumn{2}{c}{Set B2} \\
\cline{2-3}\cline{4-5}\cline{6-7}
Sample 
& $\Delta l_m^{*}$ 
& $\Delta\varepsilon_{\mathrm{eff}}$
& $\Delta l_m^{*}$ 
& $\Delta\varepsilon_{\mathrm{eff}}$
& $\Delta l_m^{*}$ 
& $\Delta\varepsilon_{\mathrm{eff}}$ \\
& (mm) & & (mm) & & (mm) & \\
\hline
1 & 1.019 & 0.05809 & 0.921 & 0.01363 & 0.914 & 0.01329 \\
2 & 1.922 & 0.10128 & 1.691 & 0.02275 & 1.690 & 0.02427 \\
3 & 2.897 & 0.15396 & 2.688 & 0.03616 & 2.700 & 0.03401 \\
4 & 3.902 & 0.21493 & 3.917 & 0.04487 & 3.911 & 0.04527 \\
5 & 4.909 & 0.24604 & 5.024 & 0.06095 & 4.942 & 0.05469 \\
6 & 5.958 & 0.30927 & 6.077 & 0.06917 & 6.084 & 0.07174 \\
7 & 7.004 & 0.32887 & 7.061 & 0.08510 & 7.087 & 0.08311 \\
8 & 7.967 & 0.36837 & 8.061 & 0.09720 & 8.157 & 0.09856 \\
\hline
\end{tabular}
\begin{minipage}{0.95\linewidth}
\footnotesize
\vspace{0.5mm}\hspace{-1.2mm}
$^{*}$Both $\Delta l_m$ and
$\Delta\varepsilon_{\mathrm{eff}}$ are referenced to
the unperturbed resonator with an air-filled sensing
volume.
\end{minipage}
\end{table}

\begin{figure}[!b]
    \centering
    \includegraphics[width=0.98\columnwidth]{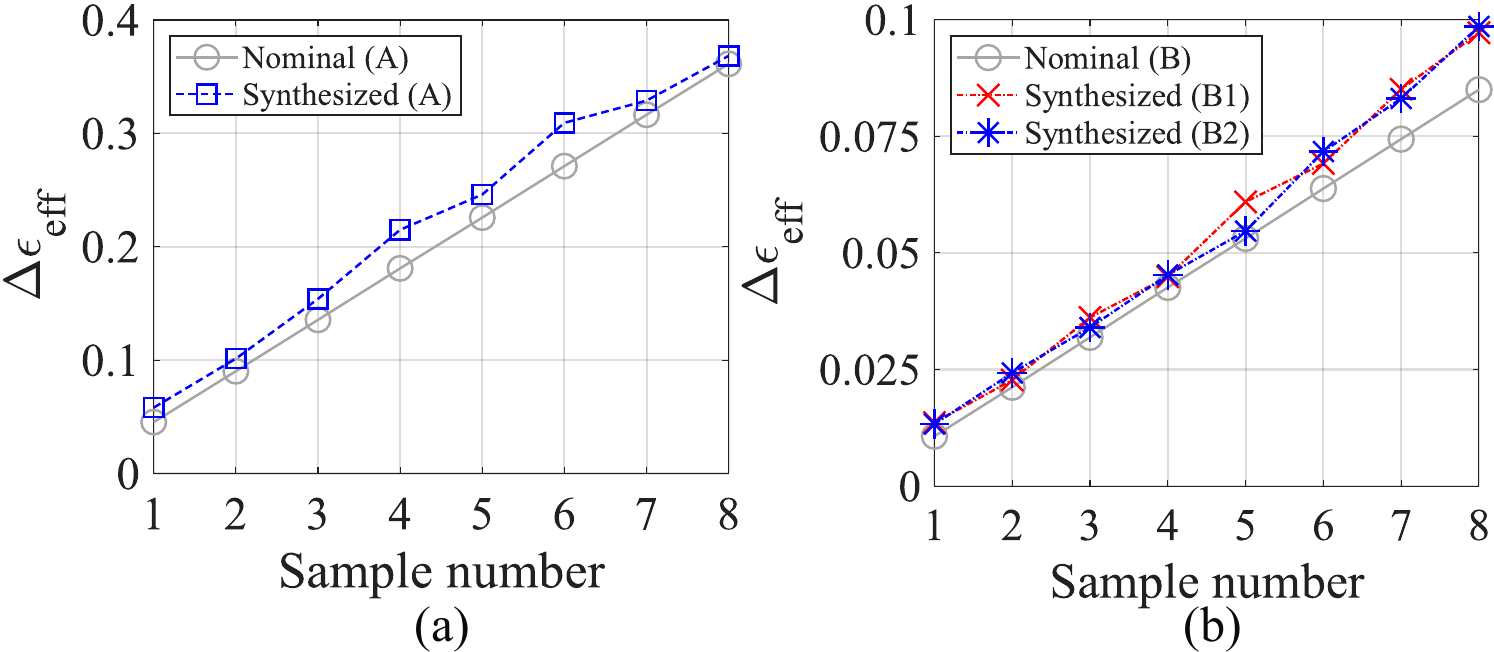}
    \caption{Comparison between the nominally designed and experimentally synthesized effective-permittivity perturbations $\Delta\varepsilon_{\mathrm{eff}}$: (a) Set A and (b) Sets B1 and B2. The nominal values are calculated using the design parameters, while the synthesized values account for the measured dimensions of the fabricated inclusions and the experimentally characterized dielectric properties of COC.}
    \label{fig:Fig_11}
\end{figure}

\begin{figure*}[!t]
    \centering
    \includegraphics[width=2.1\columnwidth]{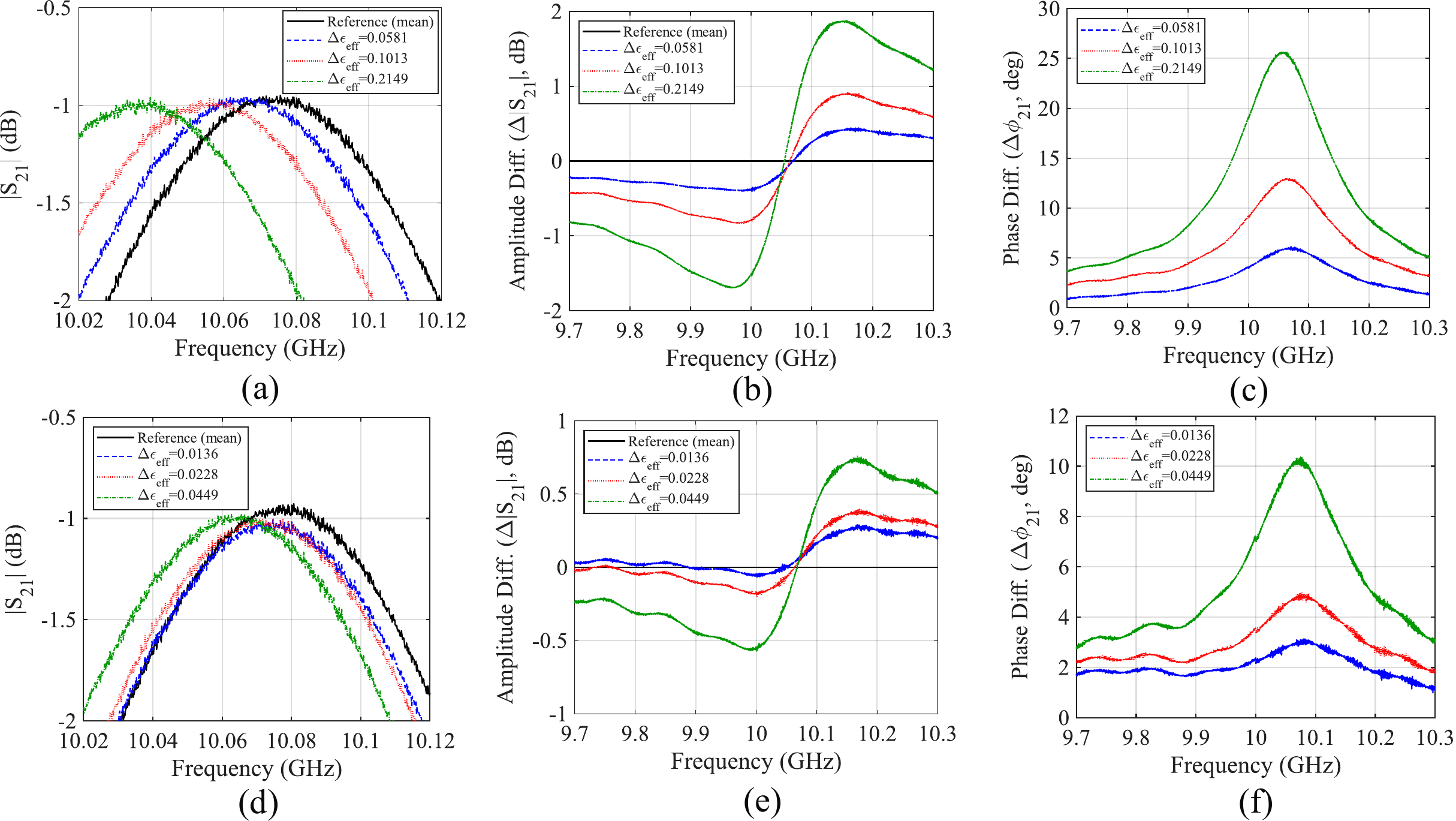}
    \caption{Measured transmission responses for selected synthesized effective-permittivity perturbations $\Delta\varepsilon_{\mathrm{eff}}$ in (a)--(c) Set A and (d)--(f) Set B1. Subfigures (a) and (d) show the transmission magnitude $|S_{21}|$, (b) and (e) show the magnitude variation $\Delta|S_{21}|$, and (c) and (f) show the phase variation $\Delta\phi_{21}$. The reference response corresponds to the unperturbed resonator with an air-filled sensing volume. All responses are averaged over ten repeated measurements.}
   \label{fig:Fig_12}
\end{figure*}

Fig.~\ref{fig:Fig_10} shows the fabricated COC inclusion samples. Two inclusion sets are designed according to the normalized cross-sectional areas selected from the design map in Fig.~\ref{fig:Fig_7}. The nominal inclusion thickness is $d_m=0.3$~mm for all samples. \textbf{Set A} employs a nominal inclusion width of $w_m=17$~mm, corresponding to the design target of $\Delta\varepsilon_{\mathrm{eff}}\approx0.04$. \textbf{Set B} employs a reduced nominal width of $w_m=4$~mm, corresponding to the design target of $\Delta\varepsilon_{\mathrm{eff}}\approx0.01$. Since Set B represents the more challenging low-contrast perturbation case, three independently fabricated groups (B1--B3) are used. Set A and each group of Set B comprise eight samples with progressively increasing nominal inclusion lengths. Groups B1 and B2 are used to evaluate fabrication repeatability, while Group B3 is used to investigate the influence of resonator positioning on the measured sensing signatures. The fabricated inclusions of Sets A, B1, and B2 are dimensionally characterized using a Mitutoyo PJ-A3000 profile projector following the procedure detailed in Section~S2-B of the Supplementary Material. The synthesized effective-permittivity perturbations are calculated using \eqref{eq:11}, based on the extracted inclusion dimensions, the characterized sensing volume, and the experimentally determined dielectric contrast. Table~\ref{tab:tab_1} summarizes the actual inclusion lengths and the corresponding synthesized effective-permittivity perturbations, referenced to the unperturbed resonator.

Fig.~\ref{fig:Fig_11} compares the nominal and synthesized effective-permittivity perturbations for Sets A, B1, and B2. The synthesized perturbations are generally larger than the nominally designed values. This is mainly attributed to the increased inclusion volumes resulting from deviations in the fabricated inclusion thicknesses, as discussed in Section~S2-D of the Supplementary Material. Sets B1 and B2 exhibit
similar trends, with a maximum absolute difference of
0.00626 between corresponding samples, which remains
below the nominal design perturbation of 0.01.
The observed differences are accounted for by using
the synthesized perturbations of each group separately in the subsequent sensitivity analysis.

\begin{figure*}[!t]
    \centering
    \includegraphics[width=2\columnwidth]{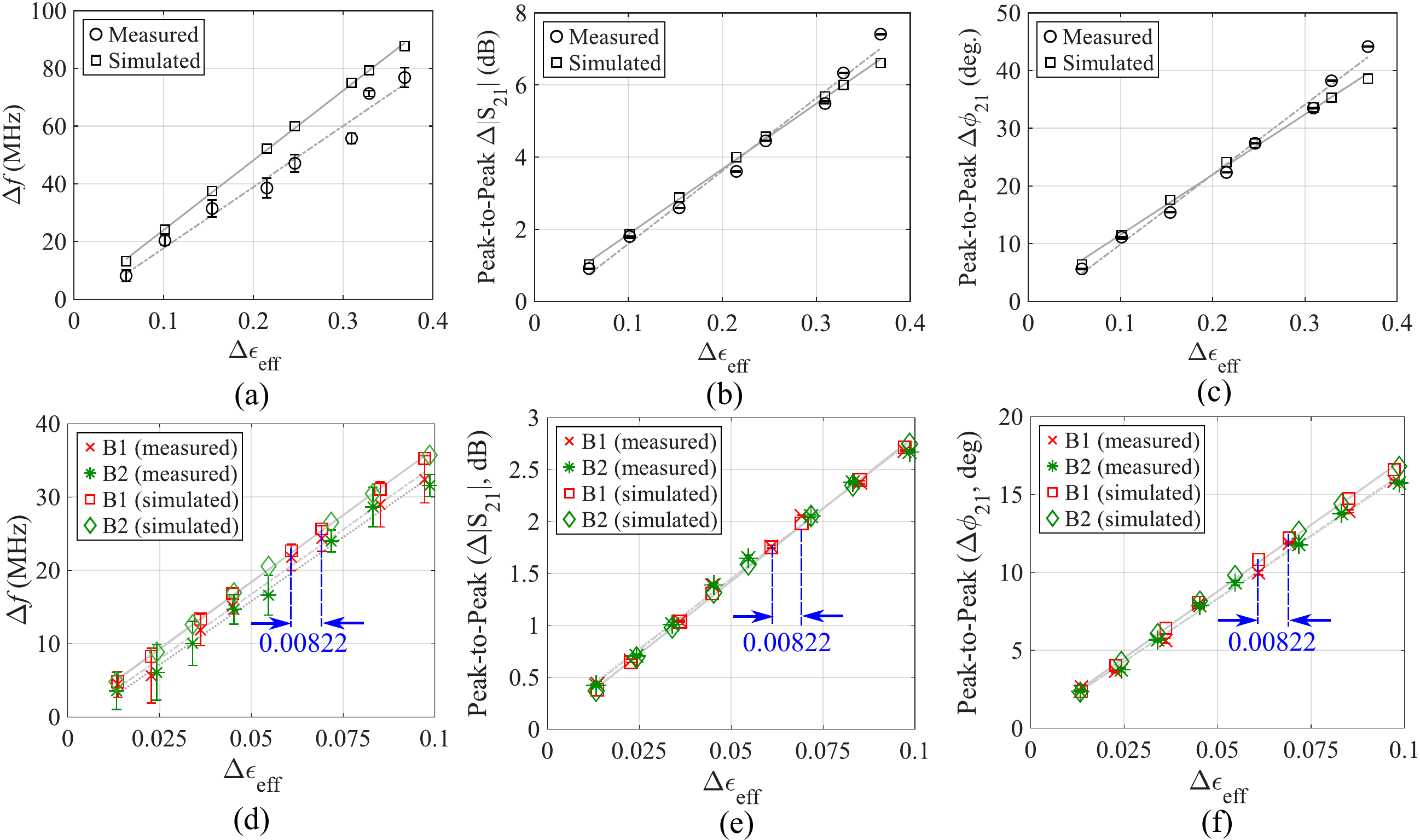}
    \caption{Measured and simulated microwave sensing signatures as functions of the synthesized effective-permittivity perturbation $\Delta\varepsilon_{\mathrm{eff}}$ for (a)--(c) Set A and (d)--(f) Sets B1 and B2. Subfigures (a) and (d) show the resonance-frequency shift $\Delta f$, (b) and (e) show the peak-to-peak magnitude variation $\Delta|S_{21}|_{\mathrm{pp}}$, and (c) and (f) show the peak-to-peak phase variation $\Delta\phi_{21,\mathrm{pp}}$. The measured results are reported as the mean of ten repeated measurements, with error bars representing one SD. The corresponding linear fits are included for comparison and sensitivity evaluation. The highlighted interval in (d)--(f) indicates the lowest effective-permittivity difference of 0.00822 between Samples 5 and 6 of Set B1.}
   \label{fig:Fig_13}
\end{figure*}

Fig.~\ref{fig:Fig_12} shows the measured transmission responses for selected synthesized effective-permittivity perturbations from Sets A and B1. As the synthesized effective permittivity perturbation increases, the resonance peak shifts toward lower frequencies, as shown in Fig.~\ref{fig:Fig_12}(a) and (d). The magnitude variation (Eq.~\ref{eq:2}) exhibits positive and negative extrema on opposite sides of the resonance, while the phase variation (Eq.~\ref{eq:3}) exhibits a pronounced peak around the resonance frequency. The peak-to-peak values of both responses increase with increasing effective-permittivity perturbation. Similar trends are observed for Sets A and B1, despite the considerably smaller perturbations in Set B1. Measurement noise introduces local ripples around the resonance peak, see Fig.~\ref{fig:Fig_12}(a) and (d). These ripples vary between repeated measurements and can affect the determination of the resonance-peak location, leading to fluctuations in the extracted resonance frequency. In contrast, the magnitude and phase signatures are extracted from the peak-to-peak values of their differential responses and do not depend on the precise frequency locations of their extrema. Consequently, the magnitude and phase signatures are expected to exhibit greater robustness against measurement noise, resulting in higher measurement repeatability than the frequency signature, as demonstrated in Section~\ref{Sec: Measurement Uncertainty and Detection Limit}.

To quantify the response linearity and sensitivity, Fig.~\ref{fig:Fig_13} plots the measured and simulated resonance-frequency shifts, peak-to-peak magnitude variations, and peak-to-peak phase variations as functions of the synthesized effective-permittivity perturbation $\Delta\varepsilon_{\mathrm{eff}}$. Linear fits are applied to the mean measured signatures and the corresponding simulated signatures. The sensitivity of each signature is determined from the slope of its linear fit. The corresponding fitting parameters are summarized in
Tables~\ref{tab:tab_2} and~\ref{tab:tab_3}.

For Set A, shown in Fig.~\ref{fig:Fig_13}(a)--(c),
all three measured sensing signatures exhibit highly
linear responses, with $R^2$ values ranging from
0.9757 to 0.9910. The measured sensitivities of the
frequency, magnitude, and phase signatures are
211.74~MHz, 20.18~dB, and $120.89^\circ$ per unit
change in effective relative permittivity, respectively.
Compared with the corresponding simulated sensitivities,
the measured frequency sensitivity is approximately
12.3\% lower, while the measured magnitude and phase
sensitivities are approximately 11.5\% and 15.9\% higher,
respectively. Overall, the measured and simulated
results exhibit good agreement in their linear response
trends over the investigated perturbation range.

For Sets B1 and B2, shown in Fig.~\ref{fig:Fig_13}(d)--(f),
all three measured sensing signatures exhibit highly
linear responses, with $R^2$ values ranging from
0.9927 to 0.9967. The measured frequency sensitivities
are 352.35 and 348.03~MHz for Sets B1 and B2,
respectively. The corresponding magnitude sensitivities are 27.27 and 26.95~dB, while the phase sensitivities are $162.13^\circ$ and $160.75^\circ$, respectively, per unit change in effective relative permittivity. The measured sensitivities deviate from their corresponding simulated values by less than 5.8\% for all three signatures. Furthermore, the relative differences between the measured sensitivities of Sets B1 and B2, normalized to their respective mean values, remain below 1.3\%. These results demonstrate good agreement between measurements and simulations and high sensitivity reproducibility across the two independently fabricated sample groups.

Of particular importance is the effective-permittivity difference of 0.00822 between Samples 5 and 6 of Set B1, highlighted in Fig.~\ref{fig:Fig_13}(d)--(f). This difference corresponds to 0.822\% of the unperturbed effective permittivity. The corresponding differences in the measured mean magnitude and phase signatures are 0.295~dB and $1.89^\circ$, respectively, both substantially exceeding their associated measurement SDs. These results experimentally demonstrate the capability of the proposed sensing approach to distinguish effective-permittivity states separated by less than 1\%. A quantitative evaluation of the measurement repeatability and detection limits is provided in Section~\ref{Sec: Measurement Uncertainty and Detection Limit}.

It is important to distinguish between the synthesized effective-permittivity perturbation, which is determined by the dielectric contrast and normalized volume perturbation, and the resulting sensing signatures, which depend on the electromagnetic interaction between the inclusion and the resonator field.

According to first-order cavity perturbation theory
\cite[Sec.~6.7, p.~308]{Pozar2012}, and assuming an
approximately uniform electric-field distribution
along the $z$-direction, the normalized resonance-frequency variation for a nonmagnetic dielectric perturbation can be expressed using \eqref{eq:11} and \eqref{eq:13} as:

\begin{equation}
\frac{\Delta f_r}{f_{r,0}}
=
-\frac{V_s W_m}{
2\displaystyle\int_{V_c}
\varepsilon_r|\mathbf{E}_0|^2\,dV
}
\Delta\varepsilon_{\mathrm{eff}}
\label{eq:18}
\end{equation}

\noindent
where $\Delta f_r=f_{r,p}-f_{r,0}$ is the resonance-frequency variation, $\mathbf{E}_0$ is the
unperturbed electric field, $\varepsilon_r$ is the
relative permittivity of the unperturbed resonator, and $V_c$ is the cavity volume.  $W_m$ is the inclusion field weighting factor, defined as:

\begin{equation}
W_m=
\frac{1}{A_m}
\int_{A_m}|\mathbf{E}_0(x,y)|^2\,dA
\label{eq:21}
\end{equation}

\noindent
where $A_m=d_mw_m$ is the inclusion cross-sectional area. 

Since Sets A and B sample different portions of the non-uniform electric-field distribution along the $y$-direction, they exhibit different values of $W_m$ and, consequently, different frequency
sensitivities. Within each set, however, $W_m$ remains approximately constant, since the perturbation is introduced along the $z$-direction while maintaining the inclusion cross-sectional dimensions and position. This supports the observed linear relationship between the synthesized effective-permittivity perturbation and the resonance-frequency variation within each set.

\begin{table}[!b]
\centering
\caption{
Linear fitting parameters of the measured and simulated
microwave sensing signatures for Set A, with
$x=\Delta\varepsilon_{\mathrm{eff}}$ as the independent
variable. The sensitivities are expressed per unit change in effective relative permittivity.
}
\label{tab:tab_2}
\footnotesize
\setlength{\tabcolsep}{3pt}
\resizebox{\columnwidth}{!}{%
\begin{tabular}{llrlr}
\hline
Signature & Case & Sensitivity & Fit equation & $R^2$ \\
\hline
$\Delta f$ (MHz) & Meas. & 211.737 & $y=211.737x-3.440$ & 0.9757 \\
 & Sim. & 241.570 & $y=241.570x-0.130$ & 0.9995 \\
\hline
$\Delta |S_{21}|_{\mathrm{pp}}$ (dB) & Meas. & 20.184 & $y=20.184x-0.418$ & 0.9874 \\
 & Sim. & 18.096 & $y=18.096x+0.054$ & 0.9990 \\
\hline
$\Delta\phi_{21,\mathrm{pp}}$ (deg.) & Meas. & 120.894 & $y=120.894x-2.181$ & 0.9910 \\
 & Sim. & 104.265 & $y=104.265x+1.119$ & 0.9973 \\
\hline
\end{tabular}%
}
\end{table}

\begin{table}[!t]
\centering
\caption{
Linear fitting parameters of the measured and simulated
microwave sensing signatures for Sets B1 and B2, with
$x=\Delta\varepsilon_{\mathrm{eff}}$ as the independent
variable. The sensitivities are expressed per unit
change in effective relative permittivity.
}
\label{tab:tab_3}
\footnotesize
\setlength{\tabcolsep}{3pt}
\resizebox{\columnwidth}{!}{%
\begin{tabular}{llrlr}
\hline
Signature & Case & Sensitivity & Fit equation & $R^2$ \\
\hline
$\Delta f$ (MHz) & B1 (Meas.) & 352.350 & $y=352.350x-0.872$ & 0.9927 \\
 & B1 (Sim.) & 365.192 & $y=365.192x+0.103$ & 0.9994 \\
 & B2 (Meas.) & 348.026 & $y=348.026x-1.600$ & 0.9930 \\
 & B2 (Sim.) & 364.038 & $y=364.038x+0.220$ & 0.9993 \\
\hline
$\Delta |S_{21}|_{\mathrm{pp}}$ (dB) & B1 (Meas.) & 27.270 & $y=27.270x+0.084$ & 0.9956 \\
 & B1 (Sim.) & 28.007 & $y=28.007x+0.022$ & 0.9993 \\
 & B2 (Meas.) & 26.947 & $y=26.947x+0.103$ & 0.9949 \\
 & B2 (Sim.) & 27.958 & $y=27.958x+0.026$ & 0.9991 \\
\hline
$\Delta\phi_{21,\mathrm{pp}}$ (deg.) & B1 (Meas.) & 162.125 & $y=162.125x+0.224$ & 0.9953 \\
 & B1 (Sim.) & 171.004 & $y=171.004x+0.224$ & 0.9989 \\
 & B2 (Meas.) & 160.754 & $y=160.754x+0.248$ & 0.9967 \\
 & B2 (Sim.) & 170.597 & $y=170.597x+0.255$ & 0.9987 \\
\hline
\end{tabular}%
}
\end{table}

\section{Measurement Uncertainty and Detection Limit}
\label{Sec: Measurement Uncertainty and Detection Limit}

To assess the measurement repeatability and detection
capability of the proposed sensing approach, the variability of the three microwave sensing signatures is investigated through repeated measurements, independent resonator positioning trials, and reference measurements in the absence of a permittivity perturbation.

For each sample in Sets A, B1, and B2, the three sensing signatures are individually extracted from ten repeated measurements, from which their mean and SD are calculated. The results are summarized in Table~\ref{tab:tab_4}. To quantitatively compare the repeatability of the three signatures, the relative standard deviation (RSD), defined as the ratio of the SD to the corresponding mean, is evaluated for each sample. 

For Sets A, B1, and B2, the maximum RSD of the frequency signature reaches 23.63\%, 66.25\%, and 71.83\%, respectively. In contrast, the maximum RSDs of the magnitude and phase signatures are approximately 4.1\% and 5.4\%, respectively, across all three sets. The difference in relative variability becomes particularly pronounced for small effective-permittivity perturbations, for which the frequency shifts are comparable to their measurement fluctuations. These results demonstrate the higher repeatability of the magnitude- and phase-based signatures under the investigated measurement conditions.

\begin{table*}[!t]
\centering
\caption{
Measured microwave sensing signatures for Sets A, B1,
and B2, reported as mean $\pm$ SD obtained from ten repeated measurements of each sample. The corresponding synthesized effective-permittivity perturbations are reported in Table~\ref{tab:tab_1}.
}
\label{tab:tab_4}
\footnotesize
\setlength{\tabcolsep}{3pt}
\resizebox{\textwidth}{!}{%
\begin{tabular}{c|ccc|ccc|ccc}
\hline
& \multicolumn{3}{c|}{Set A}
& \multicolumn{3}{c|}{Set B1}
& \multicolumn{3}{c}{Set B2} \\
\cline{2-10}
Sample
& $\Delta f$ (MHz)
& $\Delta |S_{21}|_{\mathrm{pp}}$ (dB)
& $\Delta\phi_{21,\mathrm{pp}}$ (deg.)
& $\Delta f$ (MHz)
& $\Delta |S_{21}|_{\mathrm{pp}}$ (dB)
& $\Delta\phi_{21,\mathrm{pp}}$ (deg.)
& $\Delta f$ (MHz)
& $\Delta |S_{21}|_{\mathrm{pp}}$ (dB)
& $\Delta\phi_{21,\mathrm{pp}}$ (deg.) \\
\hline
1 & $8.14 \pm 1.92$ & $0.912 \pm 0.014$ & $5.65 \pm 0.12$
  & $4.44 \pm 1.75$ & $0.438 \pm 0.018$ & $2.64 \pm 0.14$
  & $3.55 \pm 2.55$ & $0.422 \pm 0.014$ & $2.37 \pm 0.08$ \\
2 & $20.37 \pm 1.64$ & $1.801 \pm 0.016$ & $11.14 \pm 0.09$
  & $5.62 \pm 3.73$ & $0.659 \pm 0.014$ & $3.66 \pm 0.09$
  & $6.06 \pm 3.80$ & $0.707 \pm 0.014$ & $3.75 \pm 0.14$ \\
3 & $31.44 \pm 2.92$ & $2.597 \pm 0.010$ & $15.41 \pm 0.06$
  & $11.85 \pm 2.14$ & $1.041 \pm 0.008$ & $5.62 \pm 0.16$
  & $10.02 \pm 2.99$ & $1.010 \pm 0.015$ & $5.67 \pm 0.12$ \\
4 & $38.55 \pm 3.40$ & $3.604 \pm 0.015$ & $22.35 \pm 0.08$
  & $15.11 \pm 1.08$ & $1.386 \pm 0.009$ & $7.95 \pm 0.10$
  & $14.67 \pm 2.03$ & $1.388 \pm 0.019$ & $7.87 \pm 0.12$ \\
5 & $47.10 \pm 2.99$ & $4.452 \pm 0.009$ & $27.40 \pm 0.06$
  & $21.75 \pm 1.79$ & $1.757 \pm 0.014$ & $9.97 \pm 0.14$
  & $16.59 \pm 2.70$ & $1.648 \pm 0.028$ & $9.33 \pm 0.16$ \\
6 & $55.76 \pm 1.85$ & $5.488 \pm 0.007$ & $33.51 \pm 0.07$
  & $24.33 \pm 1.75$ & $2.052 \pm 0.009$ & $11.86 \pm 0.10$
  & $23.99 \pm 1.49$ & $2.052 \pm 0.015$ & $11.79 \pm 0.10$ \\
7 & $71.34 \pm 1.00$ & $6.335 \pm 0.009$ & $38.23 \pm 0.08$
  & $28.98 \pm 3.08$ & $2.377 \pm 0.015$ & $13.92 \pm 0.09$
  & $28.64 \pm 2.68$ & $2.376 \pm 0.016$ & $13.78 \pm 0.05$ \\
8 & $76.84 \pm 3.41$ & $7.412 \pm 0.019$ & $44.16 \pm 0.04$
  & $32.40 \pm 3.22$ & $2.679 \pm 0.008$ & $15.84 \pm 0.09$
  & $31.57 \pm 1.50$ & $2.669 \pm 0.011$ & $15.74 \pm 0.12$ \\
\hline
\end{tabular}%
}
\end{table*}

\begin{figure}[!t]
    \centering
    \includegraphics[width=0.8\columnwidth]{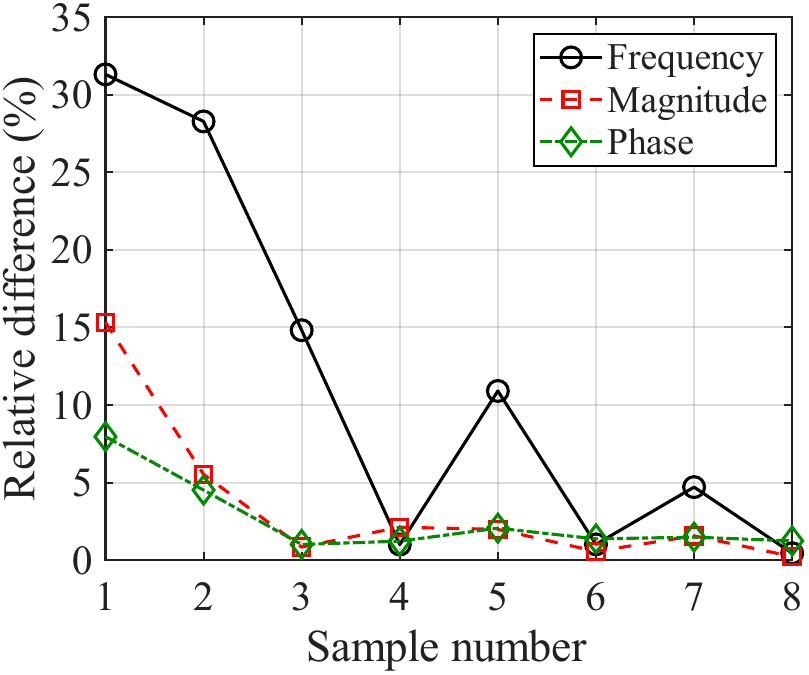}
    \caption{Relative absolute differences between the mean sensing signatures obtained from two independent resonator positioning trials (P1 and P2) for the eight samples of Set B3.
}
    \label{fig:Fig_14}
\end{figure}

To further investigate the influence of resonator positioning inside the waveguide, the eight samples of Set B3 are characterized in two independent positioning trials, denoted as P1 and P2, with ten repeated measurements per sample in each trial. The sensing signatures are extracted using the averaged reference response corresponding to each positioning trial. For each sample and sensing signature, the relative absolute difference between the two trials is calculated by normalizing the absolute difference between their mean values to the arithmetic mean of the two values. The resulting relative differences are shown in
Fig.~\ref{fig:Fig_14}. Across the eight samples, the mean relative absolute differences between the two positioning trials are 11.56\%, 3.52\%, and 2.61\% for the frequency, magnitude, and phase signatures, respectively, with corresponding maximum values of 31.31\%, 15.33\%, and 7.96\%. The largest relative differences occur for Sample~1, for which small absolute variations translate into larger relative differences. 

The mean absolute differences are 0.960~MHz, 0.0272~dB, and $0.1680^\circ$, with corresponding maximum values of 2.085~MHz, 0.0622~dB, and $0.2145^\circ$, respectively. For comparison, the minimum differences between the mean signatures of consecutive samples within either positioning trial are 1.620~MHz, 0.174~dB, and $1.280^\circ$, respectively. The maximum absolute differences between the positioning trials remain considerably below these values for the magnitude and phase signatures, whereas the corresponding frequency difference exceeds its minimum separation. The higher variability of the frequency signature
may arise from the combined effects of resonator
repositioning and measurement noise. Overall, the
magnitude and phase signatures exhibit higher
reproducibility between the two positioning trials,
consistent with the measurement repeatability results
reported in Table~\ref{tab:tab_4}.

The detection capability of each sensing signature is evaluated by first characterizing its baseline variability in the absence of a permittivity  perturbation ($\Delta\varepsilon_{\mathrm{eff}}=0$). For each baseline configuration, the ten individual reference measurements are compared with their averaged response, and the three sensing signatures are extracted following the same procedure adopted for the perturbed measurements. Although the three signatures are ideally zero, measurement fluctuations give rise to nonzero apparent frequency, magnitude, and phase variations. The corresponding mean and SD are summarized in Table~\ref{tab:tab_5}. Since Sets B1 and B2 share the same reference measurements, their baseline statistics are reported jointly.

Based on the baseline statistics, the detection threshold for each sensing signature $y$ is defined according to the $3s$ criterion as:

\begin{equation}
T_y = \mu_{y,0} + 3s_{y,0}
\label{eq:22}
\end{equation}

\noindent
where $\mu_{y,0}$ and $s_{y,0}$ are the mean and SD of the corresponding sensing signature in the absence of a permittivity perturbation, respectively.

Using the experimentally extracted linear fitting parameters reported in Tables~\ref{tab:tab_2} and~\ref{tab:tab_3}, the limit of detection (LOD) in terms of the synthesized effective-permittivity perturbation is estimated as:

\begin{equation}
\mathrm{LOD}_y =
\frac{T_y-b_y}{S_y}
\label{eq:23}
\end{equation}

\noindent
where $S_y$ and $b_y$ are the sensitivity and intercept of the corresponding experimentally obtained linear fit, respectively. The estimated LODs are expressed as percentage changes relative to the unperturbed effective permittivity where $\varepsilon_{\mathrm{eff},0}=1$ for the air-filled sensing volume.

\begin{table}[!t]
\centering
\caption{
Baseline variability of the three microwave sensing
signatures in the absence of an effective-permittivity
perturbation ($\Delta\varepsilon_{\mathrm{eff}}=0$).
The values are reported as mean $\pm$ SD}
\label{tab:tab_5}
\footnotesize
\setlength{\tabcolsep}{3pt}
\resizebox{\columnwidth}{!}{%
\begin{tabular}{lccc}
\hline
Set & $\Delta f$ (MHz) &
$\Delta |S_{21}|_{\mathrm{pp}}$ (dB) &
$\Delta\phi_{21,\mathrm{pp}}$ (deg.) \\
\hline
A       & $2.550 \pm 1.778$
        & $0.1434 \pm 0.0125$
        & $1.028 \pm 0.054$ \\
B1/B2   & $2.760 \pm 2.420$
        & $0.1275 \pm 0.0099$
        & $0.989 \pm 0.056$ \\
B3 (P1) & $1.170 \pm 1.266$
        & $0.1431 \pm 0.0114$
        & $1.109 \pm 0.117$ \\
B3 (P2) & $1.500 \pm 1.219$
        & $0.1435 \pm 0.0083$
        & $1.123 \pm 0.101$ \\
\hline
\end{tabular}%
}
\end{table}

\begin{table}[!t]
\centering
\caption{
Estimated limits of detection of the three microwave sensing signatures for Sets A, B1, and B2, expressed as percentage changes relative to the unperturbed effective permittivity.
}
\label{tab:tab_6}
\small
\setlength{\tabcolsep}{8pt}
\begin{tabular}{lccc}
\hline
Set & Frequency (\%) & Magnitude (\%) & Phase (\%) \\
\hline
A  & 5.348 & 2.967 & 2.788 \\
B1 & 3.091 & 0.270 & 0.576 \\
B2 & 3.339 & 0.201 & 0.566 \\
\hline
\end{tabular}
\end{table}

As summarized in Table~\ref{tab:tab_6}, the magnitude and phase signatures exhibit lower estimated LODs than the frequency signature for all investigated sets. In particular, for Sets B1 and B2, the estimated LODs are 0.270\% and 0.201\% for the magnitude signature and 0.576\% and 0.566\% for the phase signature, respectively, whereas the corresponding frequency-based LODs exceed 3\%.

For Sets B1 and B2, the detection thresholds obtained
from \eqref{eq:22} are approximately 10.02~MHz,
0.1572~dB, and $1.16^\circ$ for the frequency,
magnitude, and phase signatures, respectively.
As reported in Table~\ref{tab:tab_4}, the smallest
investigated perturbations yield mean magnitude and phase signatures well above their corresponding detection thresholds.  The mean frequency shifts remain below the frequency-based threshold owing to the relatively large baseline variability of the frequency signature.

The experimental results presented in Fig.~\ref{fig:Fig_13} demonstrate that the magnitude and phase signatures can distinguish two samples whose effective permittivities differ by only 0.822\% of the unperturbed effective permittivity. The estimated LODs further indicate the potential for detecting sub-1\% effective-permittivity perturbations relative to the air-filled reference using these signatures.

\section{Conclusion}
\label{Sec: Conclusion}

This work presents an effective-permittivity-model-assisted experimental methodology for validating low-percentage dielectric perturbations using a volumetric slotted 1-D PhC resonator. Instead of relying on two reference materials with naturally close permittivities, the proposed approach synthesizes a prescribed effective-permittivity perturbation by controlling the inclusion volume of a known dielectric material inside a bounded sensing region. The model links the inclusion geometry, material contrast, and normalized volume perturbation to the synthesized effective-permittivity variation. The resulting perturbations are detected using three microwave sensing signatures extracted from the transmission response of the resonator, namely the resonance-frequency shift, peak-to-peak magnitude variation, and peak-to-peak phase variation. The proposed methodology is experimentally validated
using two inclusion sets. All three signatures exhibit highly linear responses to the synthesized effective-permittivity perturbations. The magnitude and phase signatures exhibit higher repeatability and lower estimated detection limits than the frequency signature. In particular, both signatures distinguish two samples whose synthesized effective permittivities differ by only 0.822\% of the unperturbed effective permittivity.

The proposed methodology can be extended to smaller
effective-permittivity perturbations by reducing the
inclusion-length increment, the normalized inclusion
cross-sectional area, or the dielectric contrast between the inclusion and host materials. The achievable perturbation levels are constrained by fabrication accuracy and dimensional characterization, while their experimental detection depends on the sensitivity, measurement noise, positioning repeatability, and baseline stability of the sensing system.

\bibliographystyle{IEEEtran}
\bibliography{reference} 
\vfill

\end{document}